# About a third of the disagreement in odor descriptions is stable and personal

Anne-Lise Saive[a,b,*]

[a] Lyfe Institute Research and Innovation Center, Écully, France

[b] UNIQUE Center (Québec Neuro-AI Research Center), Montréal, Québec, Canada

[*] Corresponding author: alsaive@institutlyfe.com

## Abstract

Odor perception is often studied through the use of descriptors, yet people describe the same odor differently. Whether this disagreement is noise around a shared percept or a stable property of each person bears on how perception maps onto language and what averaged odor spaces represent. We reanalyzed two public datasets in which people marked which listed descriptors fit each odor: in the DREAM dataset, 49 participants described several hundred molecules at two concentrations, some twice; in the Bierling dataset, 1,089 participants described 10 odors each and 60 others six odors twice, a week apart. The average description formed a map organized by pleasantness that agreed between studies, but departures from it were not only noise. About a third of the disagreement between people recurred when the same person smelled the same odor again (28-38%, depending on whether the lightest ratings counted, and 42% one week later). Each person combined descriptors in a way of their own: a person’s main axes of description captured their descriptions of new molecules better than other people’s axes, beyond what their descriptor rates explain, and combinations particular to each person were reproducible. This organization held across concentrations. In DREAM, most of this structure did not depend on the odor. It lay in how often each person used each descriptor and which descriptors they combined, with a smaller odor-specific part. Disagreement in describing odors, often taken as a sign that smells resist language, is thus partly a stable property of each describer, which averaged odor spaces leave out.

# 1. Introduction

In a typical odor perception experiment, participants smell a molecule and indicate which words from a fixed list describe it, or how well each word applies [1-3], and the resulting descriptions are used to map the organization of odor quality and to relate it to molecular structure [4-6]. However, such descriptions depend not only on perception but also on how people use the descriptors they are given [2,7-9]. Codability, the agreement between people naming the same stimulus [10], is low for smell in most of the languages examined [11], although speakers of languages with an elaborate smell lexicon name odors more easily [12-14]. Most analyses handle this variation by averaging. Averaged profiles are dominated by a few dimensions, the first of which reflects pleasantness [4,15-17], and have been described as low-dimensional, curved or categorical [18-21]. Most models that predict odor quality from molecular structure are judged by how closely they approach the panel mean [5,6]. The departure of an individual description from that mean is thus treated, implicitly, as noise around a shared response.

Whether disagreement in odor description is noise or a stable property of each person is unclear. If people differ systematically, an average can show a structure that no individual has [22]. Individual-differences scaling avoids this by giving everyone the same perceptual dimensions while letting each person weight them differently [23]. In addition, people disagree about the meaning of words, more for abstract than for concrete words [24,25], and speakers of the same language differ systematically in how they name colors [26]. In vision, individual differences in the representational geometry of objects predict individual similarity judgments [27]. Odor words are a demanding case, because their link to perception is loose: people who fail to name an odor fall back on vague, frequent and evaluative words such as “sweet” [28], and language models trained on text recover only part of the perceptual similarity between odors [29]. If individual odor descriptions carry stable structure of their own, an averaged odor space summarizes a panel rather than describing how any of its members puts smells into words.

Stable differences between people could arise from perception, from the use of words, or from both. On the perceptual side, variation in olfactory receptor genes alters the perceived intensity, pleasantness and quality of specific odorants [30-36], olfactory function varies with age, sex and population [37-39], and individual ratings of odors form olfactory fingerprints related to immunogenetic similarity [40]. Across nine cultures, differences between individuals explained more of the variance in odor pleasantness rankings than culture did [41]. When six odorants were rated on eight scales, each participant’s rating tendency across odors explained a share of the modeled variance comparable to that of the odorant, from half the odorant’s share for valence to about five times it for intensity, and person-specific patterns of respiration, heart rate and facial muscle activity predicted the ratings beyond the patterns shared by the group [42]. On the side of words, odor perception draws on memory of earlier encounters [43,44], semantic knowledge supports odor-related memory [45,46], the vocabularies of different chemosensory domains differ [47], training reshapes the vocabulary used to describe odors [48-50], odor categories and descriptors vary across cultures [51], and a verbal label can change the reported percept [52]. Sensory science has long separated differences in how assessors use a scale or select descriptors from genuine disagreement [53,54], and response styles shape answers to many kinds of questions [55,56].

Each of these sources predicts a different pattern in repeated descriptions of the same odors. If disagreement is noise around a shared percept, it should not recur when a person describes the same odor again. If people differ in ways that apply to every odor, through the criterion they use before applying a word, what each word means to them, or a perceptual sensitivity that affects many odors, their departures from the group should recur and should be largely independent of the odor, so that they can be predicted from the person’s descriptions of other odors. If people differ in how they perceive particular odors, their departures should be tied to those odors. Descriptions alone cannot fully separate perception from language, but they can show which of these patterns dominates.

We tested these predictions in two public datasets in which participants marked which descriptors from a fixed list applied to each odor. In the DREAM dataset, 49 participants each described several hundred molecules at two concentrations, with 20 molecules presented twice at each concentration [3,5]. In the dataset of Bierling and colleagues, 1,089 laypeople described 10 odors each in German, and a separate cohort of 60 described 6 odors on two occasions a week apart [57]. Repeated presentations separate stable differences from trial-to-trial variation. Descriptions of new odors test whether a person’s organization of descriptors generalizes, and randomized descriptions that keep each person’s descriptor rates and number of descriptors per odor test whether that organization goes beyond how often the person uses each word. Predicting a person’s repeat description from their descriptions of other odors separates what is independent of the odor from what is specific to it. We call the reproducible, person-specific part of the descriptions a personal signature. We asked whether the group average is itself reproducible, whether departures from it recur, whether each person organizes descriptors in a way of their own, whether that organization is stable across concentrations and over a week, and how much of it depends on the odor.

# 2. Results

## 2.1. Descriptor use is sparse and differs widely between people

In the DREAM data, participants rated 19 descriptors on 0-100 sliders that started at 0, and a descriptor was counted as applied when its slider was moved (Fig. 1A; Table S1). Each participant contributed 235-407 complete first descriptions at high concentration (median 367) of the 407 molecules with individual data, and ratings at both concentrations were available for 338 of these molecules. In the Bierling data, participants marked for each of 16 descriptors whether it applied, after giving a free description and rating the odor on eight scales. The two datasets share 57 molecules and 16 descriptors.

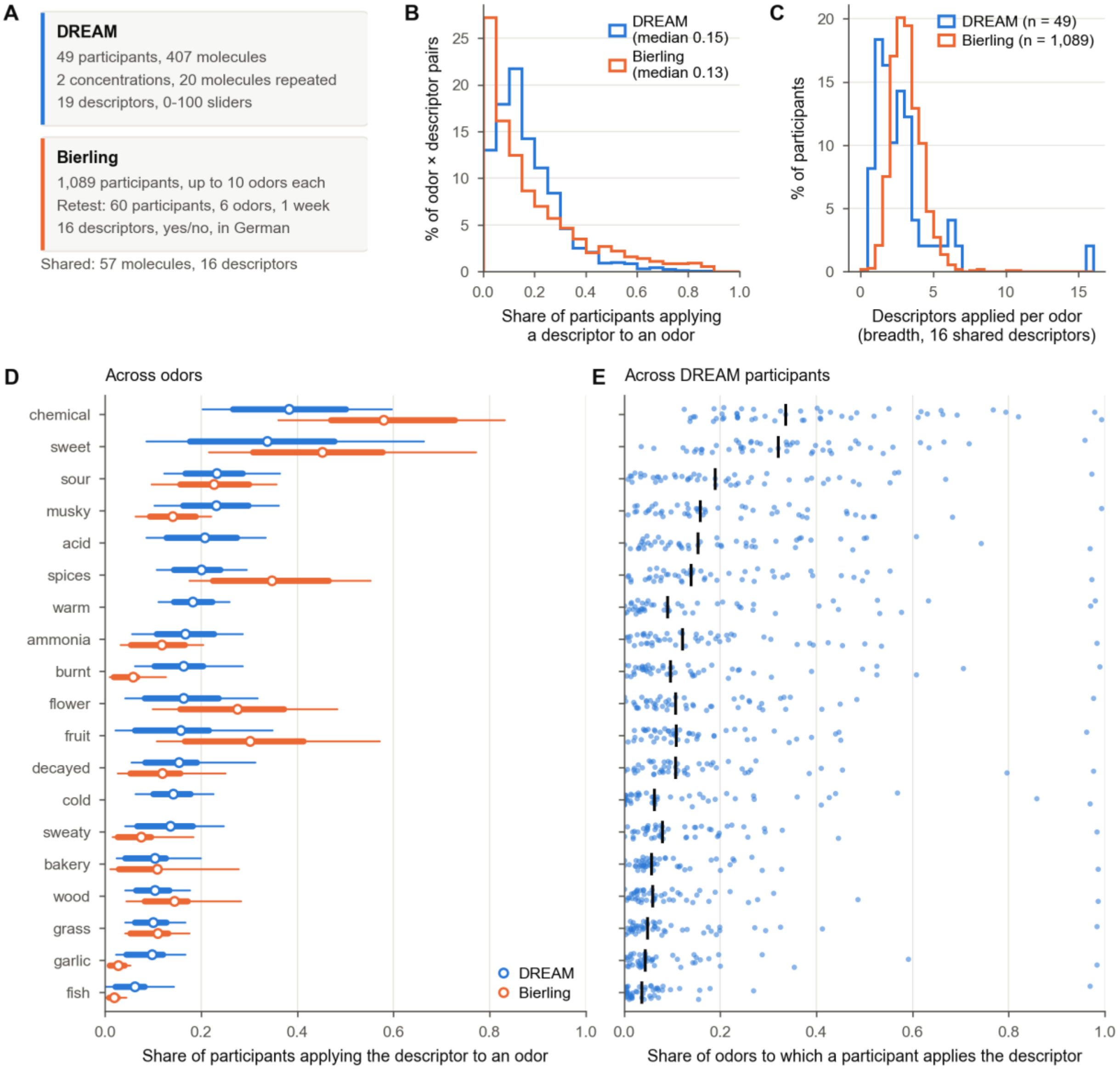

**Fig. 1. Descriptor use is sparse and differs widely between people.** (A) Design of the DREAM and Bierling studies. DREAM: 49 participants, 407 molecules with individual data, two concentrations, and 20 molecules presented twice at each concentration. Bierling: 1,089 healthy main-study participants with complete profiles, each describing up to 10 odors, and a retest cohort of 60 participants describing 6 odors on two occasions one week apart. The studies share 57 molecules and 16 descriptors. (B) Distribution of application proportions (the share of participants applying a descriptor to an odor) across odor and descriptor pairs, for first presentations at high concentration in DREAM and the Bierling main study. (C) Distribution of breadth, the mean number of descriptors a participant applied per odor, computed on the 16 shared descriptors in both datasets. (D) Variation across odors. For each descriptor, the share of participants who applied it to an odor: circles show the mean across odors, thick lines the interquartile range and thin lines the 10th to 90th percentiles. “Acid”, “warm” and “cold” were not Bierling descriptors. (E) Variation across participants. For each descriptor, the share of odors to which each DREAM participant applied it; points show participants and black ticks the median participant. The points near 1 belong to participant 46, who applied nearly all descriptors. In D and E, descriptors are ordered by their frequency in DREAM. “Ammonia” abbreviates “ammonia/urinous”.

Descriptor application was sparse in both datasets (Fig. 1B). The median share of participants applying a descriptor to an odor was 0.15 in DREAM and 0.13 in Bierling. Participants differed widely in how many descriptors they applied (Fig. 1C): on the 16 shared descriptors, DREAM participants applied a mean of 2.9 descriptors per odor (between-participant SD 2.4; range 0.7-15.7) and Bierling participants 3.1 (SD 1.1). Descriptors also differed in how strongly they depended on the odor (Fig. 1D). Across DREAM odors, the share of participants applying “sweet” ranged from 0.09 to 0.66 between the 10th and 90th percentiles of odors, whereas the range for “grass” was 0.04 to 0.17. Use of each descriptor varied many-fold across people (Fig. 1E). The 10% of participants who used “warm” least applied it to at most 1.4% of odors, whereas the 10% who used it most applied it to at least 52%, and six participants never used “cold”.

## 2.2. The group average forms a reproducible map organized by pleasantness

Averaged across participants, descriptions formed a structured map (Fig. 2A). The four leading axes of the mean profiles on 270 molecules carried 47%, 18%, 8% and 5% of the group variance. Axis 1 contrasted “sweet”, “fruit” and “flower” with “musky”, “decayed”, “sour” and “sweaty”, and axis 2 contrasted “chemical”, “acid”, “ammonia/urinous” and “cold” with “musky”, “bakery”, “decayed” and “sour”. Axis 1 tracked pleasantness, which participants rated on a separate scale in the same trial (Fig. 2B): within participants, axis-1 scores of held-out molecules correlated with pleasantness at $r = 0.62$ (95% CI 0.56-0.68). Intensity was at most weakly related to any axis ($|r| \leq 0.16$), and scores on axis 4 tracked the number of descriptors applied to an odor ($r = 0.63$, 0.58-0.68).

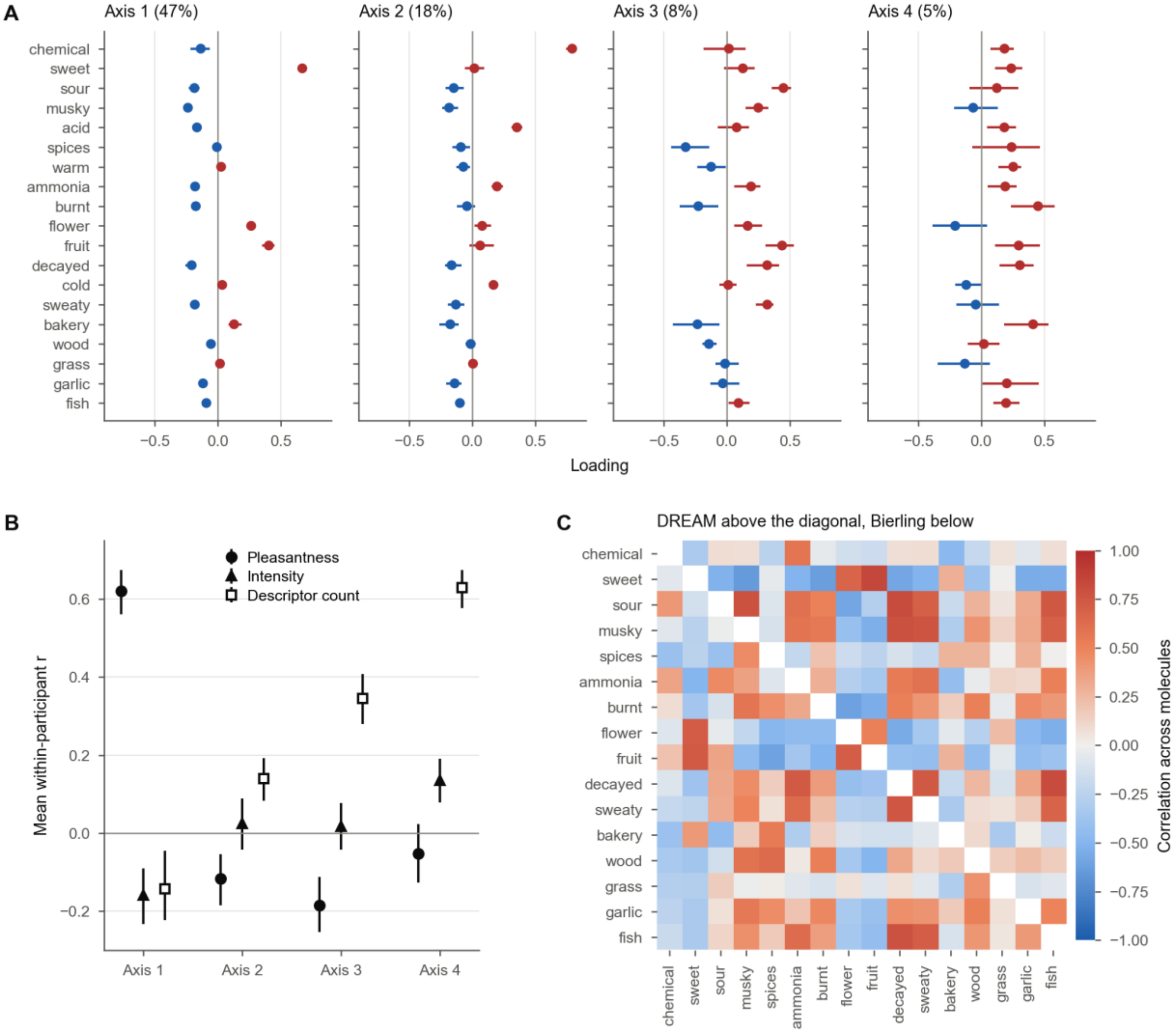

**Fig. 2. The group average forms a map organized by pleasantness that replicates across studies.** (A) Descriptor loadings of the four shared axes estimated from the mean profiles of all DREAM participants on the 270 fitting molecules, with 95% molecule-bootstrap intervals. Percentages give each axis’s share of group variance. (B) Mean within-participant correlation between held-out axis scores and the participant’s pleasantness ratings, intensity ratings and number of applied descriptors, with 95% bootstrap intervals. (C) Correlations between descriptors across the 57 shared molecules in DREAM (upper triangle) and Bierling (lower triangle), computed from the mean profile of each study.

The map replicated in the independent Bierling data, collected in German with a yes-or-no response for each descriptor (Fig. 2C). On the 57 shared molecules and 16 shared descriptors, the correlations between descriptors across the mean profiles of the two studies agreed at Spearman $\rho = 0.81$ (molecule-jackknife 95% CI 0.70-0.91), compared with median $\rho = 0.89$ and 0.95 between profiles computed from random halves of the participants within DREAM and within Bierling. Of the 13 descriptor pairs that differed between studies (Fig. S1), eight involved “sour” and four “spices”, whose German equivalents carry different ranges of meaning: “sauer” was the only acidity term in the Bierling list, and “würzig” also means savory or aromatic. The group average is therefore a reproducible summary of how a panel describes odors, organized by pleasantness and largely shared across studies and languages.

## 2.3. About a third of the disagreement between people recurs

If departures from the average were noise, a person’s second description of an odor should differ from their first as much as two people’s descriptions differ. We measured disagreement as the probability that two descriptions of the same odor differ on a descriptor (Fig. 3A). On the 20 DREAM molecules presented twice at high concentration, two participants’ descriptions differed on 26.3% of descriptors (95% CI 21.1-31.8) and a participant’s own two descriptions on 16.3% (13.7-19.0). The reproducible share of disagreement, one minus the ratio of within-person to between-person disagreement, was 37.9% (26.6-49.5) at high concentration and 33.1% (21.5-45.3) at low concentration. In the Bierling cohort tested one week apart, it was 42.3% (32.3-50.9). DREAM descriptors were rated on sliders, and ratings of 5 or less out of 100 made up 16.7% of applications; when they were not counted, the reproducible share was 28.8% (22.6-34.9) at high and 28.7% (20.7-35.8) at low concentration (Section 4.2).

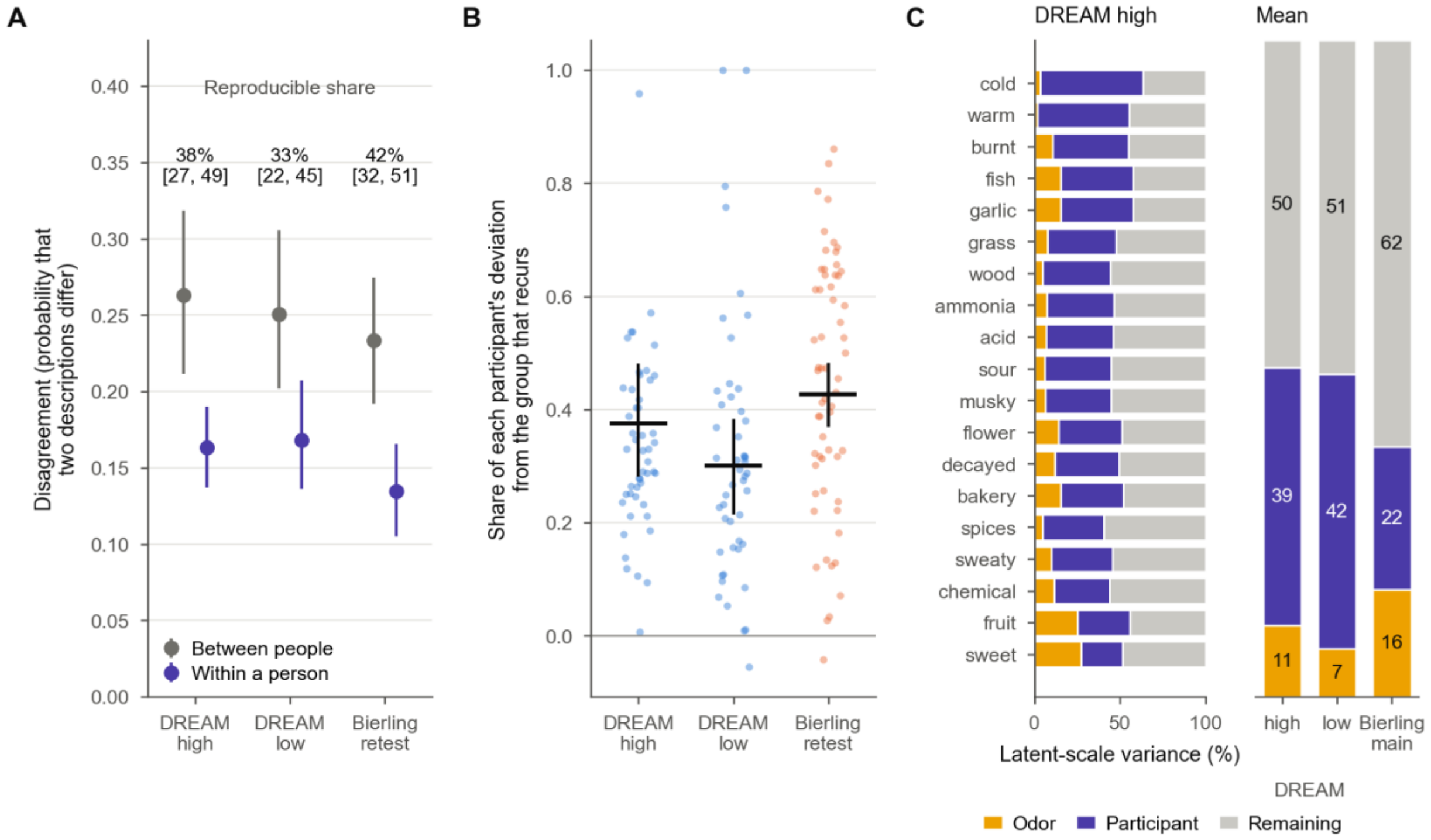

**Fig. 3. About a third of the disagreement between people recurs on repeated presentation.** (A) Disagreement between two participants’ descriptions of the same odor and between one participant’s two descriptions of it, with the resulting reproducible share, for DREAM at high and low concentration and for the Bierling retest cohort. (B) Share of each participant’s squared deviation from the other participants’ mean that recurred across presentations. Points show participants; black lines show the group estimate (ratio of the group means of recurring and total deviation) with its 95% interval. (C) Shares of latent-scale variance attributed to odor, participant and the remaining component by crossed logistic mixed models, for each descriptor in DREAM at high concentration and averaged across descriptors in DREAM at both concentrations and in the Bierling main study. In A and B, error bars are 95% bootstrap intervals, resampling participants and molecules jointly (participants only for the Bierling cohort in B).

The same held for each person (Fig. 3B). Under the assumption that trial-to-trial variation is independent between presentations, the part of a person’s deviation from the other participants’ mean that recurs across presentations estimates their stable distance from the group, which we call the recurring deviation. It accounted for 37.6% (28.3-47.8) of the total deviation at high concentration (30.3% when ratings of 5 or less were not counted), 30.1% (21.7-38.1) at low concentration and 42.7% (37.1-48.0) one week apart, and it was positive for 49 of 49 DREAM participants at high concentration, 48 of 49 at low concentration and 59 of 60 in the Bierling cohort. In data simulated without individual differences, the estimator returned a mean of 0.0001 per participant, molecule and descriptor, compared with 0.049 observed (Fig. S2A). Crossed logistic mixed models gave the same picture (Fig. 3C; Table S2). Averaged across descriptors, participant effects accounted for 39.2% of the latent-scale variance in descriptor application and molecule effects for 10.9% at high concentration, and 21.7% and 16.4% in the Bierling main study. Disagreement between people about an odor therefore contains a stable component, about a third of the total, that belongs to the people rather than to the occasion.

## 2.4. Each person organizes descriptors in a way of their own

Stable differences in how often people use each descriptor would not by themselves mean that people combine descriptors differently. To test for a personal organization, we estimated for each DREAM participant the leading axes of covariation (principal components) of their descriptions of up to 270 fitting molecules, and measured how much of the variance of their descriptions of new molecules these axes captured, always with four axes (Fig. 4A-B; participant 13 is shown in Fig. 4A). New molecules came from the published DREAM test set (69 molecules) or from a set chosen to be chemically dissimilar from the fitting molecules (68 molecules). A person’s own axes captured 54.3% of the variance of their held-out descriptions, compared with 40.7% for the group’s axes (Fig. 4C; Fig. S3A). Because a person’s own axes also absorb their descriptor rates, this advantage over the group does not by itself show a personal organization.

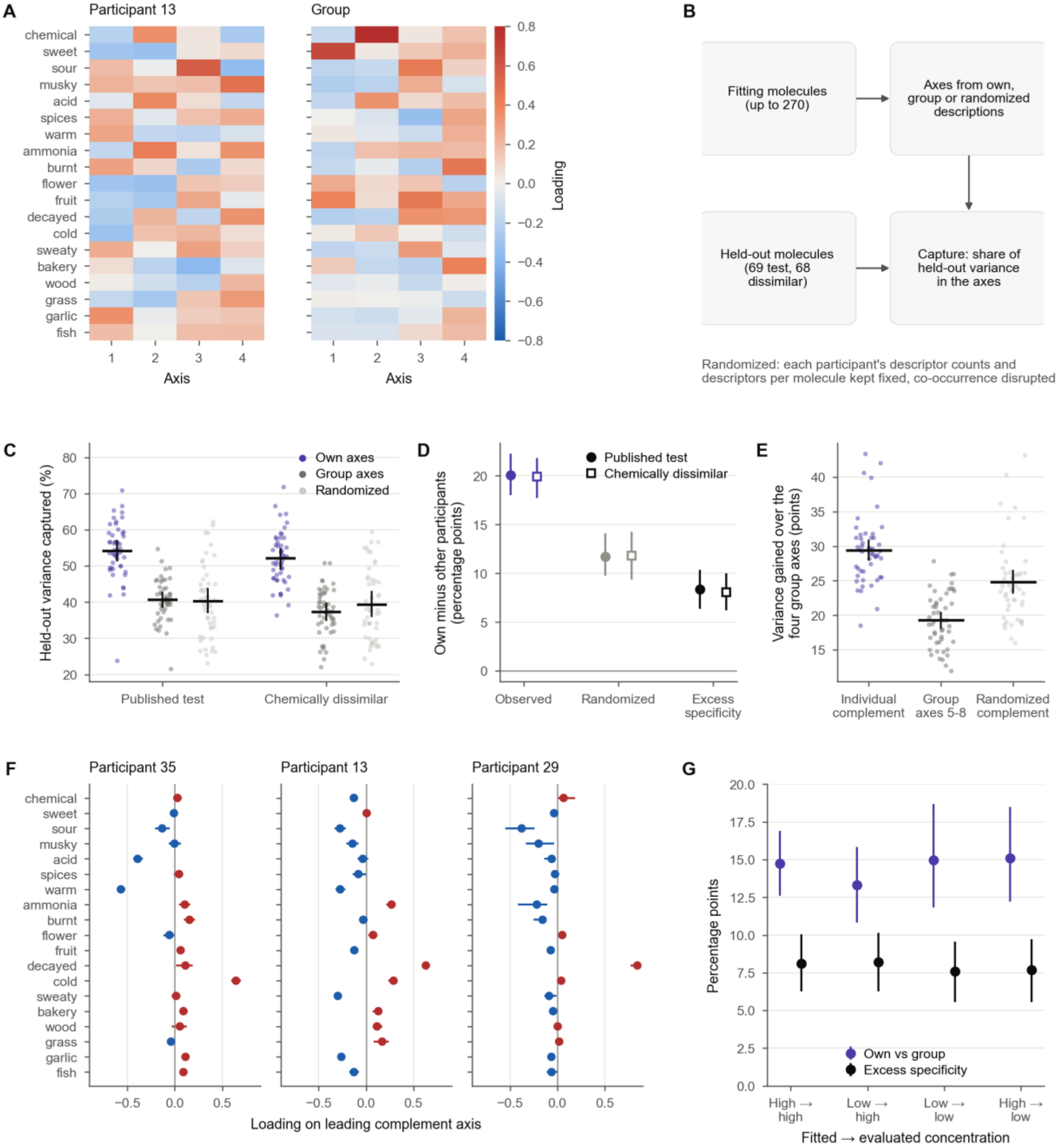

**Fig. 4. Each person organizes descriptors in a way of their own, at both concentrations.** (A) Descriptor loadings of the four leading individual axes of participant 13 and of the four group axes estimated from the other participants. Red and blue indicate opposite signs. (B) Test procedure. Axes are estimated from each participant’s descriptions of the fitting molecules and evaluated by the fraction of variance they capture in the participant’s descriptions of held-out molecules. The randomization control reshuffles each participant’s descriptions while keeping fixed the number of applications of each descriptor and the number of descriptors per molecule. (C) Variance captured in each participant’s held-out descriptions by four individual axes, four group axes and four axes estimated from randomized descriptions, for the published test partition (69 molecules) and the chemically dissimilar holdout (68 molecules). (D) Advantage of a participant’s own axes over other participants’ axes, for observed and randomized descriptions, and their difference (excess specificity). (E) Held-out variance gained by adding to the four group axes four individual complement axes (axes fitted to the part of a participant’s descriptions outside the four group axes),

the group’s fifth to eighth axes, or complement axes of randomized descriptions. (F) Descriptor loadings of the leading individual complement axis of participants 35, 13 and 29, the three participants whose complement axes were most stable under bootstrap resampling of their fitting molecules and unchanged when ratings of 5 or less were not counted; they are selected illustrations, not typical participants. Red and blue indicate opposite signs; error bars are 95% intervals from 200 bootstrap resamples of the participant’s fitting molecules. (G) Advantage of individual axes over group axes and excess specificity when axes were fitted and evaluated at the same concentration or at different concentrations, on the chemically dissimilar holdout. In C-E and G, values are means across participants; error bars are 95% intervals from bootstrap resampling of participants and molecules jointly, except in E (participants only, published test partition).

The test of a personal organization used randomized descriptions (Fig. 4B). For each participant, descriptor applications were reshuffled across the fitting molecules so that the number of applications of each descriptor and the number of descriptors per molecule were kept exactly, while which descriptors occurred together was disrupted. A person’s own axes captured 20.1 points more of their held-out variance than the axes of the other 48 participants, whereas axes fitted to randomized descriptions gave an advantage of 11.7 points, which reflects descriptor rates alone (Fig. 4D). The excess specificity, the difference between the two, was 8.3 points (95% CI 6.4-10.4; positive for 47 of 49 participants), and 8.1 points (6.2-10.0; 46 of 49) on the chemically dissimilar molecules. It was 11.5 points (9.1-13.8) when every descriptor was standardized to equal weight, 4.7 points (3.1-6.3) with eight axes instead of four, and 4.7 points (2.1-7.4) against a stricter comparator that pooled the other participants into a single set of axes (Fig. S3B). In data simulated with each participant’s application rates and the group’s response to each molecule, but with no personal way of combining descriptors, the same procedure gave 0.0 to 1.3 points (Fig. S2B; Section 4.7). The part of each description outside the four group axes was organized as well (Fig. 4E). Axes fitted to that part (individual complement axes) captured 4.6 points (3.2-5.8; 43 of 49) more held-out variance than the same axes fitted to randomized descriptions, against −0.2 to 0.6 points in the simulated data (Fig. S2C). Personal axes gave weight to descriptors that the group map uses little (Fig. 4F; Table S3). Relative to randomized descriptions, eight descriptors carried more weight in individual complement axes after Benjamini-Hochberg correction, most consistently “spices”, “grass” and “wood”, followed by “cold”, “warm”, “burnt”, “garlic” and “fish”, whereas “sweet”, “fruit”, “acid” and “chemical”, which dominate the first two group axes, carried less. In the three participants whose complement axes were most stable under resampling of their own molecules and did not depend on small ratings (Fig. 4F), the leading complement axis contrasted “cold” with “warm” and “acid” (participant 35) and “decayed”, “cold” and “ammonia/urinous” with “sweaty”, “sour” and “warm” (participant 13), and it set “decayed” against “sour” (participant 29). These axes lie outside the group map by construction; what they show is which descriptors a person’s own departures from the map involve.

## 2.5. The personal signature holds across concentrations and over a week

A personal organization of descriptors should not depend on the particular stimuli that revealed it. We fitted each person’s axes at one DREAM concentration and evaluated them on the chemically dissimilar molecules at the other (Fig. 4G). The excess specificity was 8.2 points when axes fitted at low concentration were tested at high concentration, compared with 8.1 points when both were at high concentration, and 7.7 compared with 7.6 points in the other direction. The differences, 0.1 points in each direction (95% CI −1.2 to 1.4 and −1.2 to 1.5), limit any loss from changing concentration to at most 1.2 of about 8 points.

The part of each description that lies outside the group map recurred when the same odor was presented again, and it recurred within the person rather than across people (Fig. 5). We projected each participant’s two presentations of the repeated molecules onto the complement of the four-dimensional space shared with the group, estimated from the other participants (for the Bierling cohort, from the independent main study), and correlated the two sets of scores. At high DREAM concentration, a person’s two presentations agreed at $r = 0.151$ (95% CI 0.115-0.188), compared with 0.022 (0.017-0.026) between their presentations and other participants’ presentations of the same odors (Fig. 5A). At low concentration, in the 41 participants with at least five repeated pairs, the values were 0.119 (0.082-0.156) and 0.028 (Fig. 5B). One week apart in the Bierling cohort, own agreement was 0.429 (0.371-0.484) and agreement with others 0.063 (0.053-0.072; Fig. 5C). The part of each description that the group map leaves out was thus reproducible within the person across concentrations and over a week: own agreement exceeded agreement with others for 39 of 49 DREAM participants at high concentration and 58 of 60 in the Bierling cohort.

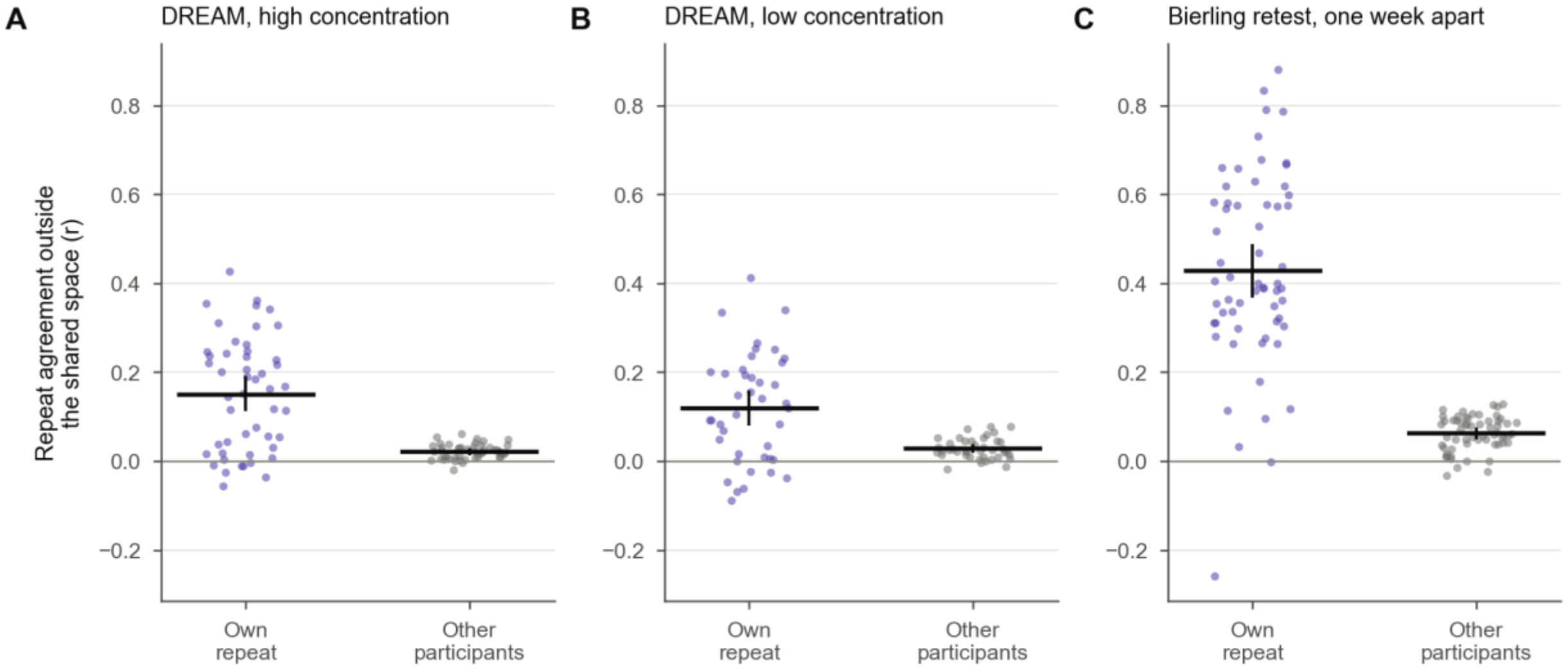

**Fig. 5. The part of each description outside the group map recurs within the person.** Correlation between the scores of a participant’s first and second presentations of the repeated molecules, projected into the complement of the four-dimensional space shared with the group (own repeat), compared with the correlation between the participant’s presentations and other participants’ presentations of the same odors (other participants). (A) DREAM, high concentration (49 participants). (B) DREAM, low concentration (41 participants with at least five repeated pairs). (C) Bierling retest cohort, with presentations one week apart (60 participants). Points show participants; bars show means with 95% participant-bootstrap intervals.

## 2.6. Most of the personal signature does not depend on the odor

We separated the personal signature into two parts in DREAM, where each person described several hundred molecules. The odor-independent part is each person’s baseline use of the descriptors: how often they apply each one (application rates) and which ones they apply together beyond what the odor implies (co-application), whatever the odor. The odor-specific part is the remainder, tied to particular odors. Both parts are defined statistically and do not presuppose a perceptual or linguistic origin.

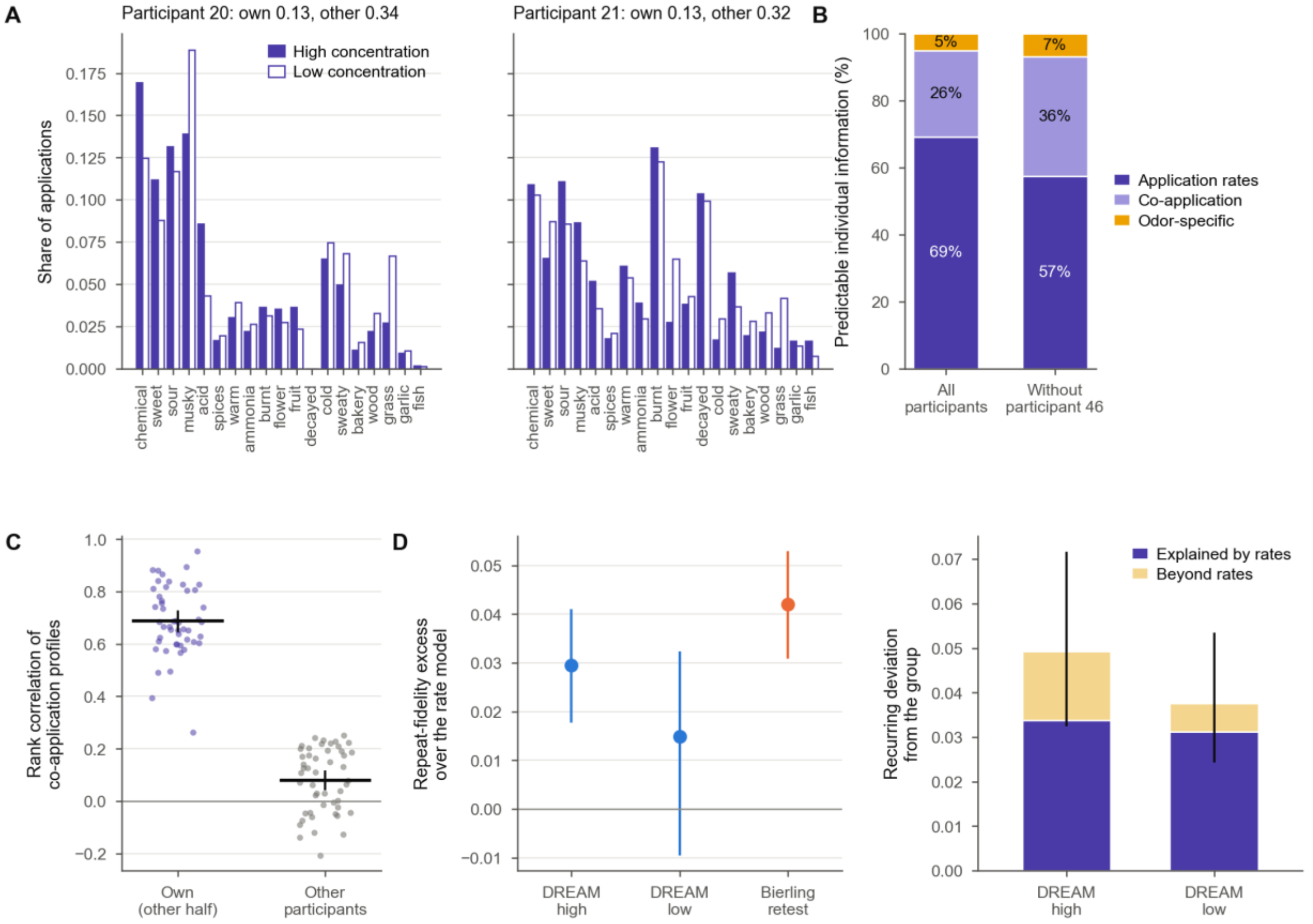

**Fig. 6. Most of the personal signature does not depend on the odor.** (A) Relative descriptor profiles (application rates divided by their sum) at high and low concentration for two example DREAM participants, the two whose high-to-low Hellinger distance was closest to the median, with that distance (own) and the mean distance to other participants’ low-concentration profiles (other). (B) Shares of the prediction gain over the group model carried by application rates, co-application and odor-specific information, from nested models predicting second presentations of the repeated molecules, for all participants and without participant 46, who applied nearly all descriptors. (C) Rank correlation of each participant’s person-specific co-application profile between random halves of the molecules (own) and with other participants’ profiles (other), averaged over 200 splits. (D) Excess repeat fidelity over the rate model after bias correction, for DREAM at high and low concentration and the Bierling retest cohort (left), and the parts of the recurring deviation from the group in DREAM explained by application rates and beyond them (right). Error bars are 95% bootstrap intervals; in the right panel they refer to the total recurring deviation.

Application rates were personal and stable (Fig. 6A). Between random halves of the high-concentration molecules, the Hellinger distance between a participant’s two relative descriptor profiles was 0.10, compared with 0.32 between one participant’s profile and another’s, and across concentrations the distances were 0.13 and 0.34. The own profile was closer for all 49 participants in both comparisons.

To weigh the two parts, we predicted each participant’s second description of the 20 repeated DREAM molecules with nested models, scored by the exact likelihood of the full 19-descriptor profile (Fig. 6B). Starting from the other participants’ responses to each molecule, we added the participant’s application rates, then their co-application, both estimated from their descriptions of other molecules, and finally their own first description of the same molecule. Mean log-loss per descriptor fell from 0.445 for the group model to 0.351 with rates, 0.317 with co-application and 0.310 with the first description. The two odor-independent terms thus carried 95% of the gain over the group model and the odor-specific term 5.1% (95% CI 2.7-8.7; improvement in 36 of 49 participants). How the odor-independent share divided between rates and co-application depended on participant 46, who applied nearly all descriptors, and on the lightest slider ratings (69% and 26% as reported, 57% and 36% without participant 46, 58% and 37% when ratings of 5 or less were not counted; Section 4.2), whereas the odor-specific share remained below 9% in every variant in which it was entered after the application rates (Fig. S4A). Entered directly after the group model, the first description captured 42% of the gain, because it also carries the person’s odor-independent use of descriptors. Because rates and co-application were estimated from about 250 molecules and the odor-specific term from a single earlier description, these shares measure what each term adds to prediction rather than the size of each part.

Which descriptors a person applied together was personal and reproducible (Fig. 6C). After removing what the odor and the person’s rates predict, the person-specific part of a participant’s co-application profile correlated at 0.69 (95% CI 0.65-0.72) between random halves of the molecules, compared with 0.08 between different participants, whose person-specific parts are by definition departures from the group (difference 0.61, 0.57-0.65; positive for 49 of 49). In data simulated without personal co-application, including data in which the number of descriptors a person applied swung from odor to odor, the difference was −0.16 to 0.10 (Fig. S2D; Section 4.7). Part of co-application was shared across people: across participants, 54 of the 171 descriptor pairs departed from independence, including “fish” with “garlic”, “fruit” with “sweet” and “musky” with “sweaty”, which were applied together more often, and “cold” with “warm”, which were applied together less often.

The odor-specific part was small but reproducible (Fig. 6D). A person’s second description of an odor resembled their first more than other participants’ descriptions did (repeat fidelity), beyond what their application rates predict. After correction for the estimator’s bias in data simulated without person-by-odor effects (Fig. S2E), this excess was 0.029 (95% CI 0.018-0.041; positive for 43 of 49) at high concentration, 0.042 (0.031-0.053) one week apart in the Bierling cohort, and 0.015 (−0.010 to 0.032) at low concentration. Measured as squared distance from the group, the part of the recurring deviation beyond application rates accounted for 31.3% (19.7-44.8) at high concentration (Fig. 6D; bias correction in Fig. S2F), more than the odor-specific share in the prediction analysis because this measure does not remove co-application. In the Bierling cohort, rates estimated from each participant’s five other odors predicted worse than the group mean (7 of 60 participants improved), so the parts could not be separated there; the part beyond rates was 49.8% (39.2-59.4) of the recurring deviation. Allowing each participant a separate slope in the rate model changed these estimates little (Fig. S4B). The descriptors with the largest recurring deviation were “musky”, “chemical”, “burnt” and “sweet” at high concentration (Fig. S5A), and “musky”, “sweet” and “burnt” were also among the four largest at low concentration (Fig. S5B).

The odor-specific part was weakly linked to perceived intensity (Table S4). On the repeated molecules, a person’s recurring deviation in intensity rating from the other participants correlated with their recurring odor-specific descriptor deviation at $\rho = 0.08$ (95% CI 0.01-0.14). In the 231 Bierling participants who completed a standard test of olfactory function, those with better function gave profiles that correlated more closely with the group profile (composite score, Spearman $\rho = 0.20$, 0.07-0.33; odor discrimination, $\rho = 0.24$, 0.11-0.36; Benjamini-Hochberg $q \leq 0.018$ among 16 exploratory tests).

The personal signature was not confined to people who apply many descriptors (Fig. S6). The excess specificity of individual axes correlated with breadth, the mean number of the 19 descriptors applied per odor ($\rho = 0.70$; Fig. S6A), as did the repeat-fidelity excess ($\rho = 0.45$; Fig. S6B). Both were present in the third of participants with the lowest breadth (0.7-1.7 descriptors per odor), with an excess specificity of 3.7 points (2.4-5.1; 15 of 16) and a repeat-fidelity excess of 0.017 (0.009-0.024; 14 of 16; Fig. S6C). For repeat fidelity, simulations that gave every participant the same person-by-odor effect reproduced a correlation with breadth of the observed size (Fig. S6D), as expected if individual effects are easier to detect in people who apply more descriptors.

## 3. Discussion

Odor descriptions combine a map shared across people, organized by pleasantness and reproduced in an independent study in another language, with a stable personal signature. About a third of the disagreement between people recurred when the same person described the same odor again, each person combined descriptors in a way that was specific to them beyond their descriptor rates, and the person-specific part of their descriptions recurred across concentrations and after a week. Across the several hundred odors each DREAM participant described, most of the signature did not depend on the odor: it lay in how often each person applied each descriptor and which descriptors they applied together, with a smaller, reproducible part tied to particular odors. A substantial part of the disagreement in describing odors is therefore a stable property of the person describing, not noise around a shared percept. Low agreement between people, often read as evidence that smells resist language [9,11], partly reflects consistent but personal ways of putting odors into words.

The shared map is the quantity that descriptions of population odor spaces have measured [6,15,19,20]. Its organization around pleasantness matches that of odor vocabularies in natural language [58,59], and its agreement across studies and languages shows that a panel average is a robust quantity. Participants with better measured olfactory function described odors more like the group, which is consistent with a perceptual contribution to the shared structure. The same results show what the map does not contain. Averaging retains the descriptor relationships that people share and cancels those particular to individuals, so a panel average need not resemble the description space of any member of the panel, as with group-averaged learning curves, whose form can differ from that of every individual curve [22]. Models of odor quality trained and judged against panel means [5,6] therefore target the shared map. Predictions for individuals [60] call for separate evaluation of the odor-independent part, which can be estimated from a person’s descriptions of any odors, and of the odor-specific part, which requires data on the odor itself.

Because most of the signature was predictable from a person’s descriptions of other odors, it concerns how a person responds across odors rather than to one odor at a time. Three sources can produce such a pattern. The first is the criterion a person uses before applying a word, and response style more generally, which rating and check-all-that-apply tasks are known to show [53,56,61]. The second is word meaning. Meanings differ between people, particularly for abstract terms [24,25], and cross-modal descriptors such as “cold”, “warm” or “sweet” are flexible and affectively loaded [62]. The third is perception that affects many odors at once: a person sensitive to the trigeminal qualities of odorants, which vary widely between individuals, would apply “cold”, “chemical” or “burnt” to many odors [63,64], and a specific anosmia to musks [65] would lower a person’s use of “musky” across every musk, the descriptor with the largest recurring deviation. Response style also contributed through very light slider ratings, which some participants gave far more often than others and which carried about a quarter of the recurring disagreement in DREAM, whereas excess specificity and person-specific co-application changed little when these ratings were not counted (Section 4.2). A stricter or looser criterion changes how often a person applies each word but not which words they apply together, so the personal organization of descriptors requires structure in how a person uses the words or perceives odors beyond a criterion for each word. Ratings on scales show a comparable pattern, with a participant’s tendency across odors explaining a share of the modeled variance comparable to that of the odorant [42]; in descriptor applications, the odor-independent part also includes which descriptors a person applies together. The descriptors on offer matter as well. The cross-study differences for “sour” and “spices” followed the range of meaning of their German equivalents, so the alternatives in a list can change what a descriptor captures [51].

The odor-specific part was smaller but reproducible at high concentration and one week apart, and it was weakly linked to perceived intensity. Variation in olfactory receptor genes alters perceived intensity, and for some odorants pleasantness [32,35], so receptor genotype could contribute to both parts: to the odor-specific part for single odorants, and to the odor-independent part when a variant affects a class of odorants that share a descriptor. An odor-specific part could also reflect knowledge of particular odor sources, as memory-based accounts of odor quality propose [43,44].

The distinction between a shared map and a personal signature applies to any domain in which a shared vocabulary is loosely tied to perception. Category judgments show that people disagree with each other and are also inconsistent with themselves [66]. For odors, a measurable part of the disagreement between people is neither inconsistency nor shared structure but a stable personal mapping, which can be estimated from a person’s descriptions of other stimuli. Individual-differences scaling models each person’s perceptual space as a reweighting of common dimensions [23]; in odor descriptions, individual axes also extended outside the space shared with the group. Studies that use words to measure perception, and accounts of odor language built on them, therefore need to distinguish the panel average from particular people, and, for individuals, how a person uses descriptors across stimuli from how that person responds to a given stimulus.

Two limits frame these conclusions and point to the next experiments. First, descriptions alone cannot separate the perceptual from the linguistic sources of the odor-independent signature. A direct test would have participants describe a diverse set of odors repeatedly across days, with the order of descriptors randomized, rate named or pictured odor sources on the same descriptors, which estimates their use of the words without smelling, and judge odor similarity without words [67] before any verbal task. The free descriptions collected in the Bierling study offer a first test of whether the same patterns appear when people choose their own words [68]. Second, repeats were at most a week apart, and in DREAM they fell within one series of sessions, where memory of an earlier answer may add to recurrence. A share at least as large one week apart, in an independent cohort that answered yes or no, argues against short-term recall and slider use as its main sources, and longer intervals would show how long the signature lasts.

Training offers a further test. Training reshapes the vocabulary used to describe odors and aligns it with expert terminology [48-50], possibly only within the domain of training [69]. A shared professional lexicon should reduce the odor-independent signature and increase agreement within trained groups. Expert classifications such as ScenTree, in which perfumery professionals assign each of 815 ingredients to olfactory families and to descriptors ranked by importance [70], provide a reference, but they are consensus averages and cannot show whether training removes individual structure or adds a shared classification to it. Following students through perfumery, flavor or wine training, with an untrained control group, repeated verbal and nonverbal measures and discrimination tests, would show whether the signature changes within the same people as their descriptions move toward expert terminology. Averaged odor descriptions are a reliable map of what people share. Each person’s descriptions add a stable signature, mostly carried across odors, that the map leaves out. Treating that signature as structure rather than noise changes what an odor space represents and makes individual differences in odor language a measurable object of study.

# 4. Methods

## 4.1. Data sources and participants

We used individual ratings from the DREAM Olfaction Prediction Challenge [5] (Synapse syn2811262), derived from the Rockefeller University Smell Study [3]. The source study tested 61 participants and analyzed 55, after excluding 6 on criteria that included the replicability of their intensity ratings for repeated stimuli; the challenge released individual ratings by 49 of them, for 480 molecules at two concentrations and for 19 of the 20 descriptors (“edible” was withheld). Stimuli were presented over 10 visits, with visits and stimuli in randomized order. For each stimulus, participants answered a fixed series of questions: they indicated whether they perceived an odor and whether they knew it, rated its intensity, pleasantness and familiarity, and, if they perceived an odor, rated each descriptor on a 0-100 slider that started at 0 and did not need to be moved [3]. Concentrations were dilutions in paraffin oil chosen per molecule, so the high and low concentrations of different molecules differ. Individual data with concentration labels were available for 407 molecules: the 338 molecules of the training file at both concentrations, and the 69 molecules of the published test partition at high concentration only. The leaderboard file was not used because it does not identify the concentration. Twenty molecules were presented twice at each concentration.

We used version 3 of the dataset of Bierling and colleagues (Zenodo record 15657278) [57]. Laypeople aged 16-45 years, recruited online, through notices and at two universities, smelled odors presented on gauze in closed containers at home or in the laboratory, at concentrations piloted to a moderate intensity. For each odor they gave a free description, rated pleasantness, intensity, familiarity, irritation, edibility, disgust, warmth and coldness on visual analogue scales, and marked for each of 16 descriptors, presented in German, whether it applied. We analyzed the healthy participants of the main study with complete descriptor profiles: 1,089 participants (740 women, 325 men, 6 other, 18 not reported; median age 24 years), each describing 10 odors, 8 from one of several odor sets and 2 anchor odors common to all sets. The 231 laboratory participants among them also completed the Sniffin’ Sticks test of odor threshold, discrimination and identification. The separate retest cohort (60 participants; 41 women, 18 men, 1 other; median age 26 years) described amyl hexanoate, benzyl acetate, carvone, γ-decalactone, maltol and p-tolyl acetate on two occasions about one week apart; amyl hexanoate follows the identification in version 3 of the dataset (CID 10886), whereas the data paper lists allyl caproate. Bierling descriptors were mapped one-to-one to the corresponding DREAM descriptors, and molecules were matched by PubChem identifier, giving 57 shared molecules (Table S5).

The present study is a secondary analysis of deidentified public datasets and involved no new participant recruitment. Behavioral testing underlying DREAM was approved and monitored by The Rockefeller University Institutional Review Board (protocol LVO-0780), and participants provided written informed consent [3]. The Bierling study was approved by the Ethics Committees of TU Dresden (361082020) and Friedrich Schiller University Jena (FSV 23/019). Participants gave written informed consent to study participation and open publication of the dataset, and written parental consent was additionally obtained for participants younger than 18 years [57]. No attempt was made to identify participants. All analyses are exploratory reanalyses of these datasets.

## 4.2. Descriptor application and profiles

A DREAM descriptor was counted as applied when its slider was moved from 0 in a completed profile; a Bierling descriptor was counted as applied when it was marked “yes”. Because sliders started at 0, a slight movement counted as an application: 16.7% of applications at high concentration were ratings of 5 or less (of 100), and five participants gave such ratings on more than a quarter of their applications. All main DREAM results were therefore recomputed with a descriptor counted as applied only when its rating exceeded 5 or 10, and with the original rule after removing the two participants with the largest share of small ratings (participants 46 and 42), using the same estimators, resampling and seeds (Table S6). Excess specificity ranged from 7.0 to 8.5 points across these rules, the complement-axis excess from 3.8 to 4.6 points, and the odor-specific share of the nested-model gain from 5.1% to 6.7%, and excess specificity under concentration transfer, repeat agreement outside the group map and person-specific co-application changed little; the split of the odor-independent share shifted from rates toward co-application (58% and 37% at $> 5$). The reproducible share of disagreement was lower, 27.9-30.5% at high concentration instead of 37.9%. Profiles with any missing descriptor were excluded. Profiles in which no descriptor was applied were retained if the descriptor ratings had been recorded, and profiles left entirely blank were excluded. Repeated presentations were kept separate: unless stated otherwise, analyses used first presentations at high concentration, and repeat analyses used the pairs of presentations that were both complete. Breadth was the mean number of descriptors applied per profile, and a participant’s application rate for a descriptor was the share of their profiles in which it was applied.

## 4.3. Disagreement and recurring deviation

For two binary profiles $x$ and $y$, disagreement was the mean over descriptors of $x(1 - y) + y(1 - x)$. Within-person disagreement was computed between a participant’s two presentations of each repeated molecule. Between-person disagreement was computed between the first presentation of one participant and the second presentation of another participant, symmetrized over presentation order and averaged over all other participants. Both quantities were averaged with equal weight per participant, and the reproducible share was $1 - D_{within}/D_{between}$. Chance-corrected agreement used the expected disagreement given each participant’s application rates.

For participant $i$, molecule $m$ and descriptor $d$, let $g$ be the mean first-presentation response of the other participants with both presentations complete, and $\delta_k = y_k - g$ for presentations $k = 1, 2$. The recurring deviation was the mean over cells of $\delta_1\delta_2 - \hat{V}ar(g)$, where $\hat{V}ar(g) = \Sigma_j\, s_j/n^2$ and $s_j = [y_{j1}(1 - y_{j2}) + y_{j2}(1 - y_{j1})]/2$ is an unbiased estimate of participant $j$’s trial variance. If trial variation is independent across presentations, the expectation of this quantity is the mean squared distance between participant $i$’s response probability and the mean of the other participants’ probabilities. The total deviation was the mean of $(\delta_1^2 + \delta_2^2)/2 - \hat{V}ar(g)$, and the reported share was the ratio of the group means of recurring and total deviation. The part beyond application rates was the mean of $(y_1 - q)(y_2 - q)$, where $q$ is the rate-model probability defined below, corrected for its bias in 100 datasets simulated from $q$ with the calibration re-estimated in each. The part explained by application rates was the recurring deviation minus the part beyond them, and therefore also contains the covariance between the two parts. Estimator unbiasedness was verified by simulation with known response probabilities and in datasets simulated without individual differences.

## 4.4. Variance partition

For each descriptor, we fitted a crossed logistic mixed model with random intercepts for molecule and participant (statsmodels BinomialBayesMixedGLM, variational Bayes; prior standard deviations of 0.5 for the log standard deviations of random effects and 2.0 for fixed effects; BFGS, with an L-BFGS-B retry when needed). Latent-scale variance shares were evaluated at the posterior means of the log standard deviations, with the logistic residual variance $\pi^2/3$, so the remaining component combines participant × molecule interaction and trial variation. The shares are descriptive, because variational estimates do not provide reliable intervals.

## 4.5. Held-out individual axes

Molecules were partitioned into 270 fitting molecules and two evaluation sets using a partition fixed before the present analyses: the 69 molecules of the published DREAM test partition, and a chemically dissimilar holdout of 68 molecules formed from the smallest clusters obtained by Butina clustering [71] of radius-2, 2,048-bit Morgan fingerprints [72] at a Tanimoto similarity cutoff of 0.40. Participants contributed 151-270 complete first-presentation fitting profiles (median 244), 44-69 profiles in the published test partition and 40-68 in the chemically dissimilar holdout.

For each participant, individual axes were the covariance eigenvectors of their binary fitting profiles, and group axes the covariance eigenvectors of the other participants’ mean profiles on the same molecules. Capture was the fraction of the participant’s held-out variance, centered on the evaluation profiles, contained in the span of the first $k$ axes ($k = 4$ unless stated). Comparisons at equal rank prevent a larger subspace from gaining an advantage solely by containing more directions. In a sensitivity analysis, descriptors were standardized to unit variance within each participant before fitting and evaluation.

The randomization control reshuffled each participant’s fitting matrix by pairwise row trades that preserved every row total (descriptors applied per molecule) and every column total (applications of each descriptor) [73]. Burn-in used 20 trades per row, and 100 matrices were retained per participant, separated by at least 1,000 trades or five times the row count, whichever was larger. Margins were checked exactly after every retained draw, and a sensitivity analysis used fourfold longer spacing. Axes of randomized matrices were evaluated on the unchanged held-out responses.

Specificity compared a participant’s own axes with the equally weighted projection matrices of the other 48 participants’ individual axes. The same comparison was made with axes of randomized matrices, and the excess specificity was the observed own-versus-other advantage minus the randomized one. A stricter pooled comparator replaced the other participants’ individual axes with the leading axes of their pooled projection matrix. Individual complement axes were the leading four covariance axes of a participant’s fitting profiles projected into the complement of the four group axes; they were compared with the group’s fifth to eighth axes and with complement axes of the randomized matrices. For concentration transfer, axes were fitted on the 270 fitting molecules at one concentration and evaluated on the chemically dissimilar holdout at the other, using training-file data at both concentrations, and transfer was the cross-concentration estimate minus the within-concentration estimate on the same evaluation molecules.

## 4.6. Shared axes and cross-study comparison

Shared axes were the covariance eigenvectors of the mean profiles of all participants on the fitting molecules. Loading intervals came from 500 molecule resamples, with resampled axes aligned to the originals by one-to-one matching on absolute cosine and sign. Within each participant, held-out scores on each shared axis were correlated (Pearson) with the participant’s pleasantness and intensity ratings and with the number of descriptors applied, and coefficients were averaged across participants, with intervals from 500 joint resamples of participants and molecules.

For complement axes, the weight of each descriptor was the corresponding diagonal element of the projection matrix of the participant’s four complement axes. It was compared with the mean projection matrix of complement axes from the randomized matrices by a Wilcoxon signed-rank test of the per-participant excess. The example participants in Fig. 4F were selected by a stability rule fixed before the analysis, to which one condition was added after the slider check: the complement axes of each participant were refitted in 200 bootstrap resamples of their fitting profiles and matched one-to-one to the original axes by squared loading cosine, and the three participants with the highest median matched squared cosine for the leading complement axis were selected. After the slider check (Section 4.2), participants whose leading complement axis changed when ratings of 5 or less were not counted (absolute cosine with the original axis below 0.9) were passed over. The condition excluded 5 of the 49 participants, among them participant 42, whose axis was the most stable under resampling but rested on small ratings (cosine 0.38); the three selected participants had cosines of at least 0.99. The selected participant with the highest stability, participant 13, is also the example in Fig. 4A.

For the 57 shared molecules and 16 descriptors, we computed each study’s mean profile per molecule from first-presentation high-concentration DREAM profiles and from the Bierling main study, and compared the off-diagonal elements of the two descriptor correlation matrices by Spearman correlation, with a delete-one-molecule jackknife interval. A descriptor pair was reported as differing between studies only if its correlation difference remained significant after Benjamini-Hochberg correction across the 120 pairs under both the jackknife and a participant-bootstrap standard error (stratified by odor set in Bierling). Split-half references divided each study’s participants into random halves (within odor set for Bierling) 200 times.

## 4.7. Rate model

Several analyses required the responses expected from a participant’s application rates alone. The rate model set $q_{imd} = \text{logistic}(a_{id} + b_{imd})$, where $a_{id}$ is a participant effect for descriptor d and $b_{imd}$ a molecule effect calibrated for each focal participant. The two sets of parameters were solved jointly by alternating bisection, so that each participant’s mean q over their rate molecules equalled their observed application rate and the other participants’ mean q on each molecule equalled their observed application rate there. Descriptors that a participant never (or always) applied were assigned $q = 0$ (or 1). The model contains the group’s response to each molecule and each participant’s application rates, with no participant × molecule term and no dependence between descriptors. Rates were computed from molecules not used for evaluation. In the Bierling retest, the model was solved separately for each odor, with rates from both occasions of the participant’s other five odors. In a sensitivity analysis, each participant received a slope on the molecule effects, $\text{logit } q_{imd} = a_{id} + c_i \, b_{imd}$, fitted by maximum likelihood on their rate molecules.

Simulated participants without a personal organization of descriptors tested whether application rates alone could produce the specificity and co-application results. In three simulated worlds, the first-presentation, high-concentration DREAM profiles were replaced by simulated profiles, keeping every participant × molecule profile, and the held-out axis and co-application analyses were rerun unchanged, with the same seeds. In the first world, descriptors were drawn independently with the rate-model probabilities q. In the second, a shift drawn for each profile from a normal distribution was added to the log-odds of all 19 descriptors, so that the number of descriptors applied varied from odor to odor; its standard deviation (0 to 3, in steps of 0.1) was chosen for each participant so that the expected variance of that number matched the participant’s observed variance (it was 0 for 31 participants), and the participant effects were solved again so that rates still matched. In the third, each profile was the real profile of a randomly chosen other participant for the same molecule, with applications of each descriptor removed or added at random so that the expected rates matched the participant’s own; this world keeps the co-application that people share and varies the number of descriptors applied from odor to odor more than observed. Five datasets were simulated in each world.

## 4.8. Repeat structure and repeat fidelity

For the structure test, the group axes for each DREAM participant were estimated from the other participants’ profiles of the non-repeated molecules and divided into the shared four-dimensional space and its 15-dimensional complement. The participant’s first and second presentations of the repeated molecules were centered on their own mean profile and projected into each space, and agreement was the Pearson correlation between the two sets of scores. Agreement with other participants paired the participant’s presentation with another participant’s opposite presentation of the same molecules, symmetrized over order and averaged over participants. Participants with fewer than five complete repeated pairs were excluded. For the Bierling retest, the shared space and its 12-dimensional complement were estimated from the main-study participants. Intervals resampled participants (2,000 resamples).

Repeat fidelity for participant i was the mean squared difference between their first presentation of a molecule and other participants’ second presentations, minus the mean squared difference between their own two presentations, symmetrized over presentation order. Its expectation under the rate model was computed exactly from $q$, and the excess was the observed value minus this expectation. Because $q$ is estimated from finite data, the excess was corrected by subtracting its mean in 100 datasets simulated from $q$, with the molecule effects re-estimated in each simulated dataset.

## 4.9. Odor-independent and odor-specific parts

The nested models were evaluated on the second presentations of the 20 repeated DREAM molecules, 741 participant × molecule pairs in total, with odor-independent terms estimated from each participant’s first presentations of the non-repeated molecules. M0 used the other participants’ application proportions, clipped to 0.01-0.99, and M1 the rate-model probabilities $q$. M2 added co-application: for each descriptor, an L2-penalized logistic regression ($\lambda = 1$; sensitivity $\lambda = 10$) on the participant’s other descriptors was fitted with $q$ as offset, by damped Newton iterations with line search. The fitted coefficients $\beta$ defined a pairwise maximum-entropy (Ising) model [74] with couplings $J = (\beta + \beta^T)/2$ and fields $h_d = \text{logit } q_d - \Sigma_e J_{de} q_e$, normalized exactly over all $2^{19}$ profiles. M3 added $\gamma_d(y_{1d} - q_d)$, the participant’s first description of the same molecule, to the fields, with $\gamma$ estimated by leave-one-participant-out under an L2 penalty of 1.0. Models were scored by the exact joint log-likelihood of each complete profile, divided by the number of descriptors. The shares of predictable individual information were ratios of successive log-likelihood gains to the total gain from M0 to M3; other orders of entry were also computed. For held-out new molecules, the odor-specific term used the participant’s mean residual response on the five fitting molecules most similar in group profile.

Co-application beyond the rate model was measured by the residual $R_i(d, e)$ = mean over molecules of $(y_{md}\, y_{me} - q_{md}\, q_{me})$, divided by $\sqrt{(v_d\, v_e)}$, where $v_d$ is the mean of $q(1 - q)$ over all participants and molecules, so that every participant is on the same scale. For shared co-application, the mean residual across participants was compared with its distribution in 200 datasets simulated from the independence model, using a normal approximation that combined the participant-bootstrap and null standard deviations, with Benjamini-Hochberg correction across the 171 pairs. Person specificity used the person-specific part of each participant’s residuals, their residuals minus the mean residuals of all participants. Across 200 random halves of the molecules, the Spearman correlation of a participant’s 171 person-specific residuals between halves was compared with the correlation between their residuals in one half and other participants’ residuals in the other, with intervals from 2,000 participant resamples. Stability of application rates was assessed with the relative descriptor profile, each participant’s application rates divided by their sum, by Hellinger distance between split halves of the molecules (200 random splits) and between the two concentrations on the 338 training-file molecules, for the same participant and for other participants.

## 4.10. Intensity, olfactory function and breadth

For each DREAM participant and repeated molecule, the intensity deviation was the participant’s intensity rating minus the other participants’ mean rating. The product of the intensity deviations on the two presentations was correlated within participants (Spearman) with the recurring odor-specific descriptor deviation, $\Sigma_d(y_{1d} - q_d)(y_{2d} - q_d)$, and coefficients were averaged across participants. For the Bierling laboratory participants, breadth, the mean squared deviation from the leave-one-out group profile, the squared deviation of application rates from the group, and the mean correlation between the participant’s profiles and the group profiles were related to the Sniffin’ Sticks threshold, discrimination, identification and composite scores by Spearman correlation, with Benjamini-Hochberg correction across the 16 tests.

Associations between breadth and the individual measures were assessed by Spearman correlation across participants and within breadth terciles. To test whether the association with repeat fidelity could arise from detectability alone, we simulated 100 datasets at each of two effect sizes, adding the same participant × molecule effect (normal on the logit scale, SD 0.5 or 1.0) to the rate-model probabilities of every participant.

## 4.11. Statistical reporting

Unless stated otherwise, 95% intervals are percentile intervals from 2,000 bootstrap resamples. DREAM intervals resampled participants and molecules jointly, with a common molecule resample across participants; Bierling retest intervals resampled participants, and those for the reproducible share of disagreement also resampled its six odors. Intervals for held-out axes are conditional on the fitted axes; resampling that includes axis estimation gave similar values (Fig. S3A). Bias-corrected estimates carry the interval of the uncorrected estimate shifted by the estimated bias. For each effect we report the number of participants whose estimate was positive; these counts describe point estimates and are not tests for individual participants. Each question is answered by one main estimate with its interval, without correction across questions, and results for individual descriptors or descriptor pairs were corrected by the Benjamini-Hochberg procedure within each list ($q < 0.05$) [75]. Analyses used Python 3.11.8, NumPy 1.26.4, pandas 2.3.3, SciPy 1.16.3, statsmodels 0.14.5 and scikit-learn 1.7.2, with RDKit for the molecule partition and fixed random seeds. Every result folder records its inputs, parameters and code version, and an automated test suite checks the estimators and data processing.

## 4.12. Data and code availability

Both datasets are public. DREAM ratings are available from the DREAM Olfaction Prediction Challenge on Synapse (https://www.synapse.org/Synapse:syn2811262) and as supplementary data to the source study [3]. The Bierling data (version 3) are deposited in Zenodo (https://doi.org/10.5281/zenodo.15657278) [57]. The analysis code and the numerical results are available from the corresponding author on request. Source datasets retain their original access and licensing terms.

## Acknowledgments

I thank Charles Findling, Sébastien Fiorucci, Zachary Mainen, Alexandre Pouget and Laura Sisson for comments that helped review and strengthen this work, and the members of the Mainen lab for discussion.

## Funding

None

## CRediT authorship contribution statement

ALS: Conceptualization, Methodology, Software, Formal analysis, Data curation, Validation, Visualization, Project administration, Writing - original draft, Writing - review & editing.

# Supplementary material

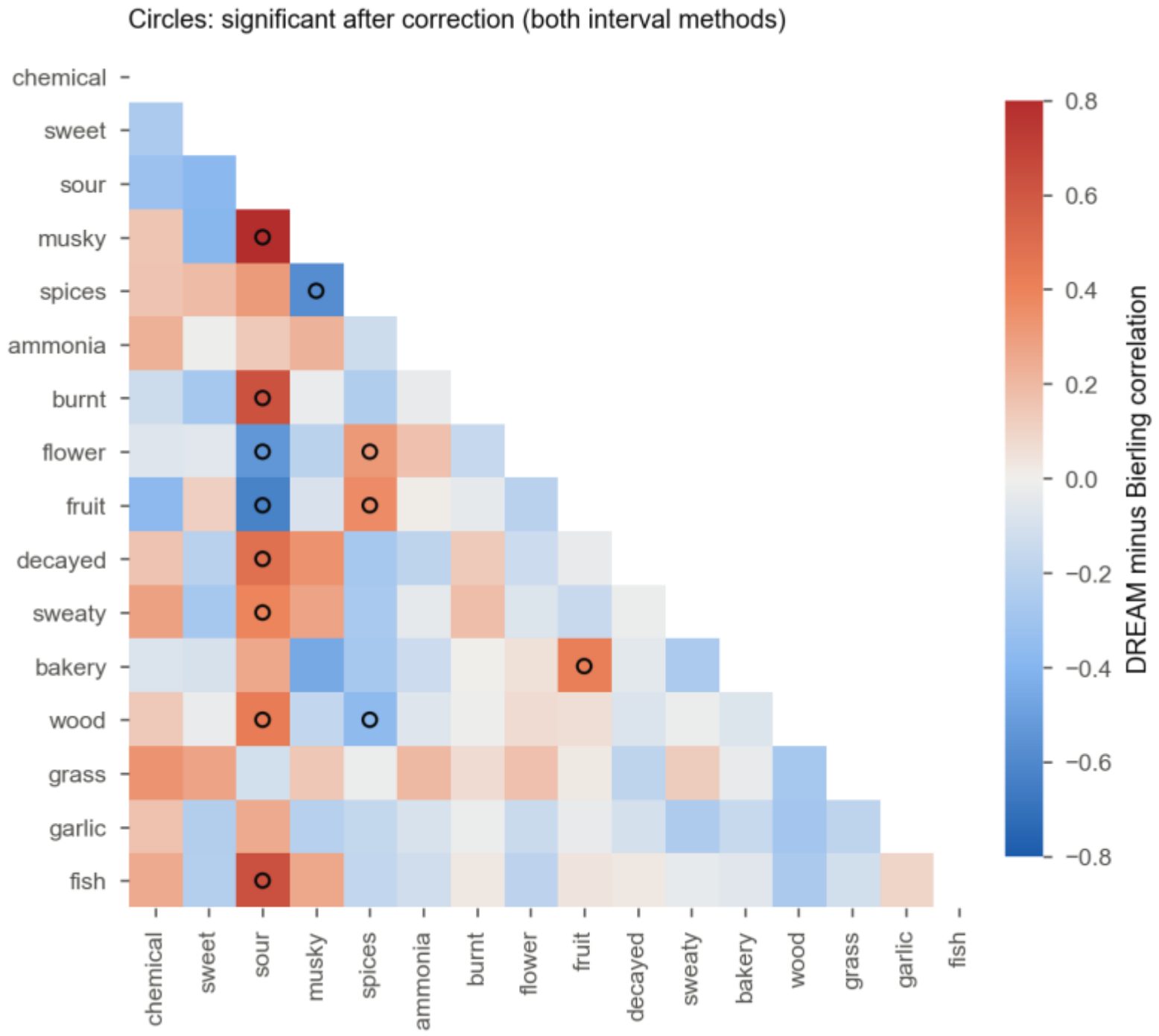

**Fig. S1. Differences between DREAM and Bierling descriptor correlations.** DREAM minus Bierling correlation between descriptors across the 57 shared molecules. Circles mark pairs that remained significant after Benjamini-Hochberg correction under both the molecule-jackknife and the participant-bootstrap standard errors.

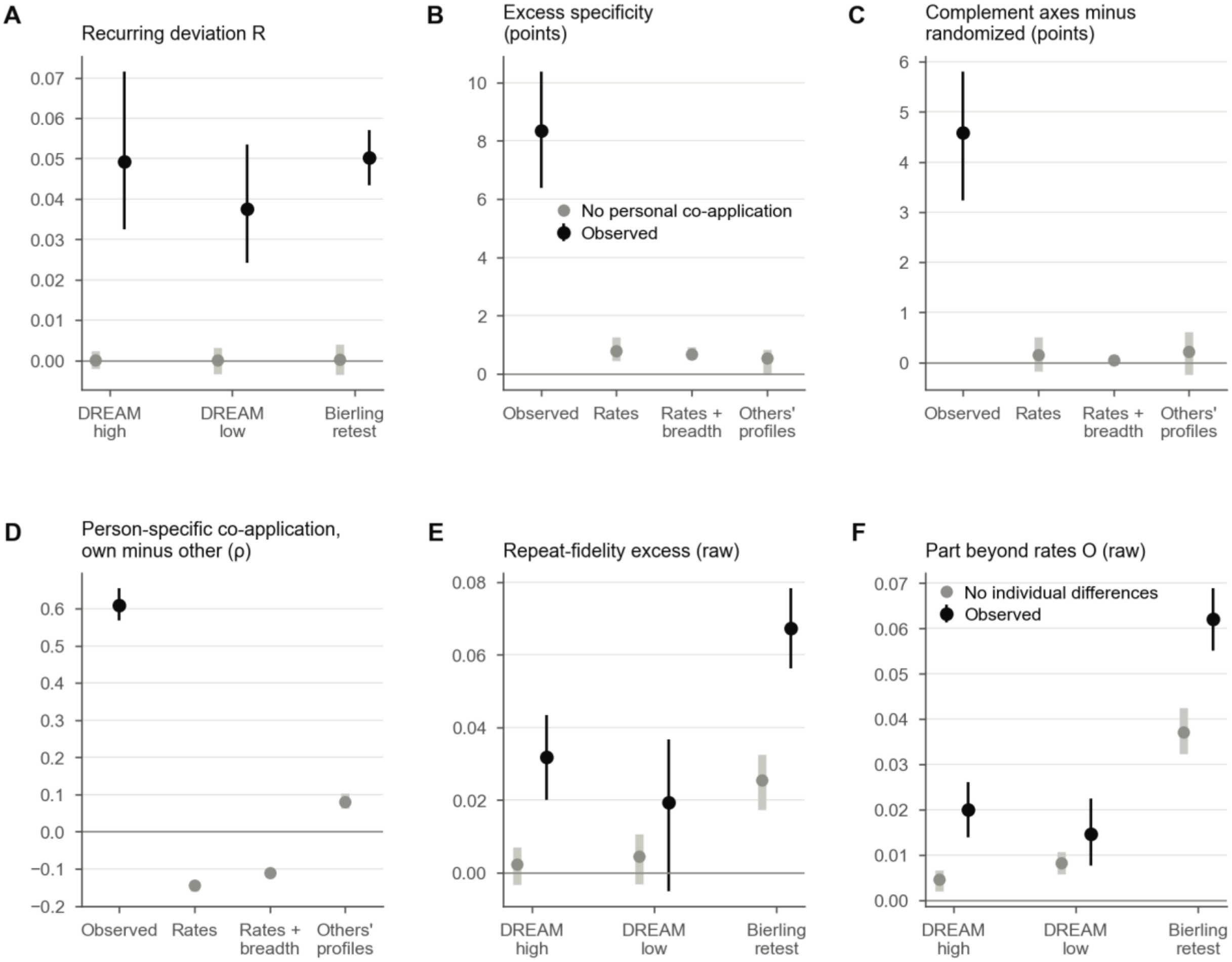

**Fig. S2. Estimator behavior in simulated data.** (A, E, F) For the recurring deviation from the group (A), the raw repeat-fidelity excess (E) and the raw part of the recurring deviation beyond application rates (F), the observed value with its 95% bootstrap interval is compared with the mean and 95% range of 100 datasets simulated without individual differences (no participant effects at all for A; no participant × odor effects for E and F), in DREAM at high and low concentration and in the Bierling retest cohort. In A, the simulated values show that the estimator is unbiased; in E and F, their means are the bias corrections applied in the text. (B-D) Excess specificity of individual axes (B) and gain of individual complement axes over complement axes of randomized descriptions (C), both in percentage points of held-out variance, and the person-specific co-application difference, own minus other participants (D), observed (with 95% bootstrap interval) and in five datasets simulated in each of three worlds without a personal organization of descriptors (mean and range): independent descriptors at each participant’s rates (Rates),

the same with odor-to-odor swings in the number of descriptors applied (Rates + breadth), and other participants’ real profiles adjusted to each participant’s rates (Others’ profiles) (Section 4.7).

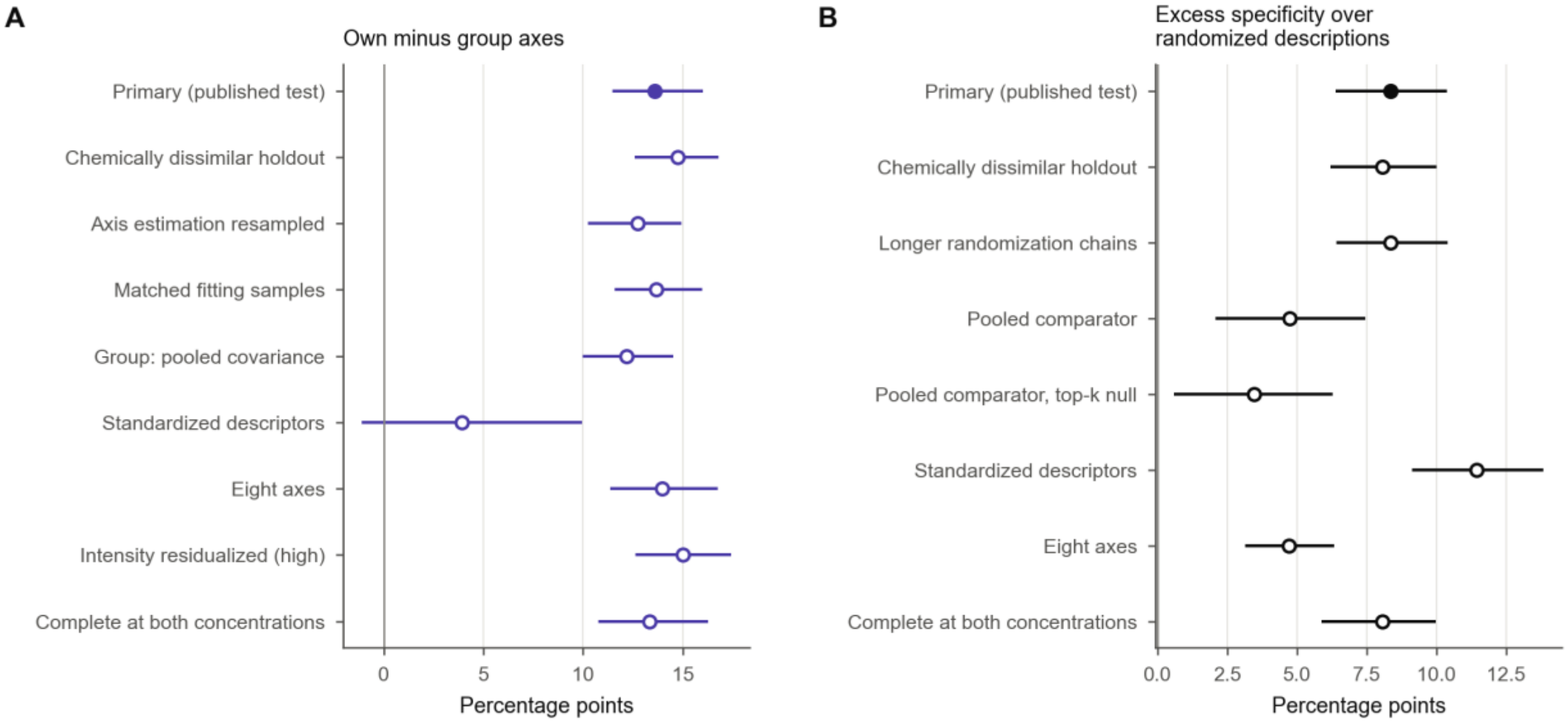

**Fig. S3. Robustness of individual held-out structure.** (A) Advantage of individual over group axes and (B) excess specificity over randomized descriptions, in percentage points of held-out variance, for the primary analysis (published test partition, four axes; filled marker) and for variants (open markers): the chemically dissimilar holdout; axis estimation repeated in each bootstrap resample (A); group axes fitted on the participant’s own fitting molecules (matched fitting samples; A) or to the mean of the other participants’ covariance matrices (pooled covariance; A); longer randomization chains (B); the other participants’ axes pooled into a single set of four axes (pooled comparator; B), with the participant’s randomized axes also reduced to their four leading axes in one version (top-k null); every descriptor standardized to equal weight; eight axes instead of four; intensity regressed out of the profiles (chemically dissimilar holdout; A); and profiles complete at both concentrations. Error bars are 95% bootstrap intervals.

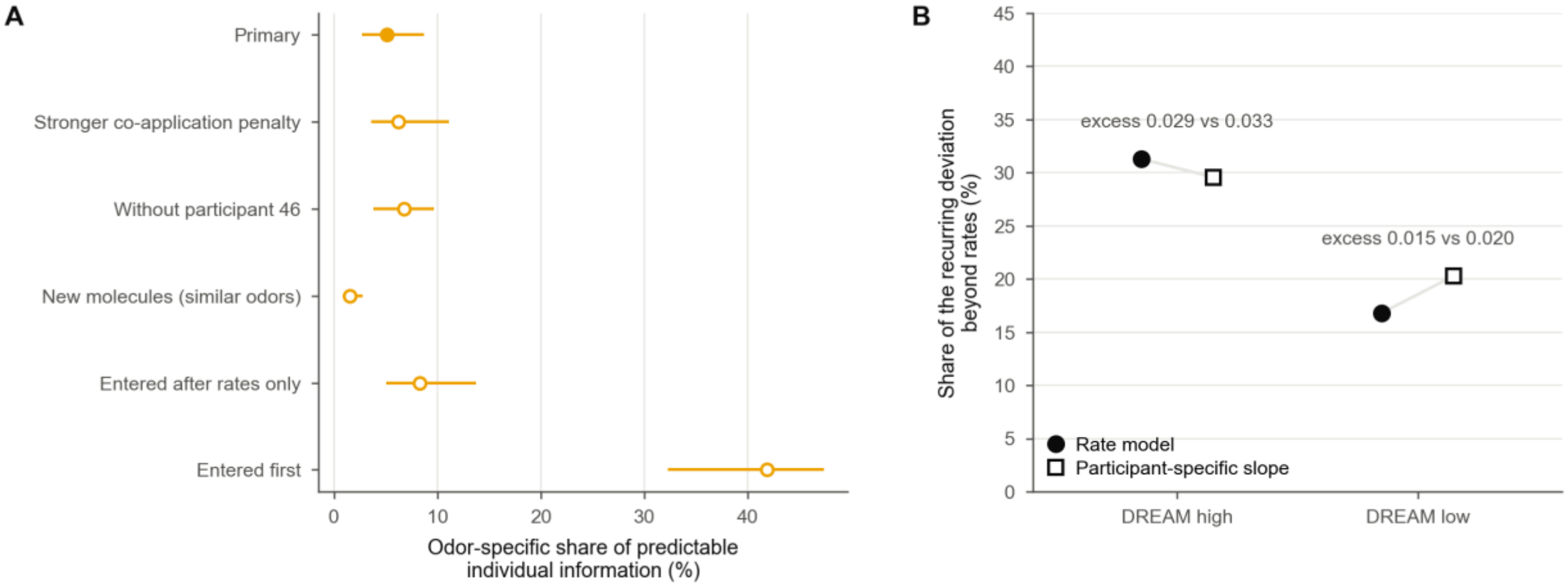

**Fig. S4. Sensitivity of the decomposition into odor-independent and odor-specific parts.** (A) Odor-specific share of predictable individual information for the primary model, a tenfold stronger penalty on co-application, without the participant who applied nearly all descriptors and for held-out new molecules, and when the odor-specific term

was entered after application rates only or directly after the group model. (B) Share of the recurring deviation beyond application rates and bias-corrected repeat-fidelity excess under the rate model and under the rate model with a participant-specific slope. In A, the primary model is shown with a filled marker.

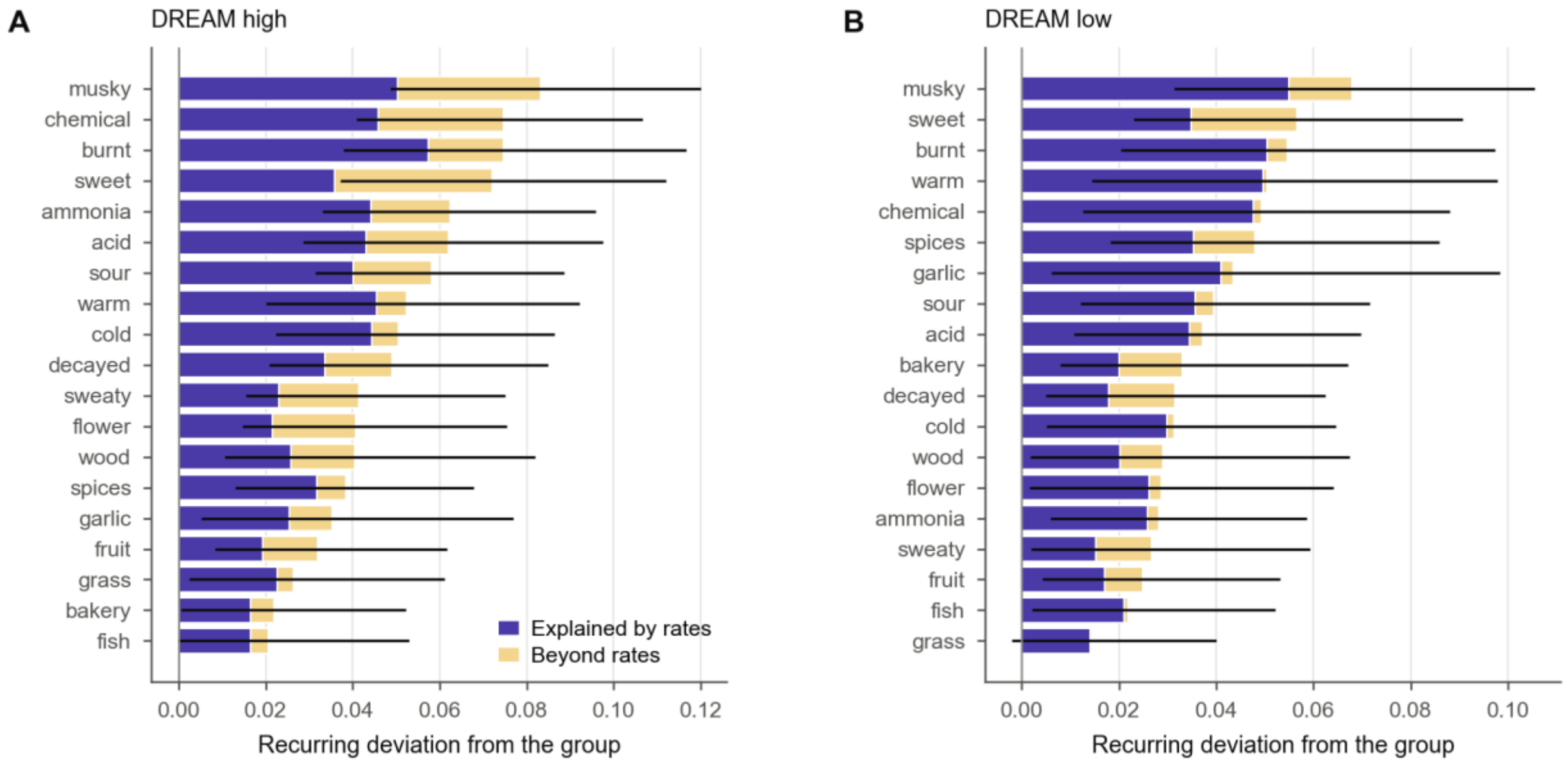

**Fig. S5. Recurring deviation by descriptor.** Recurring deviation from the group for each descriptor, divided into the parts explained by application rates and beyond them, in DREAM at high (A) and low (B) concentration. Lines show 95% bootstrap intervals of the total.

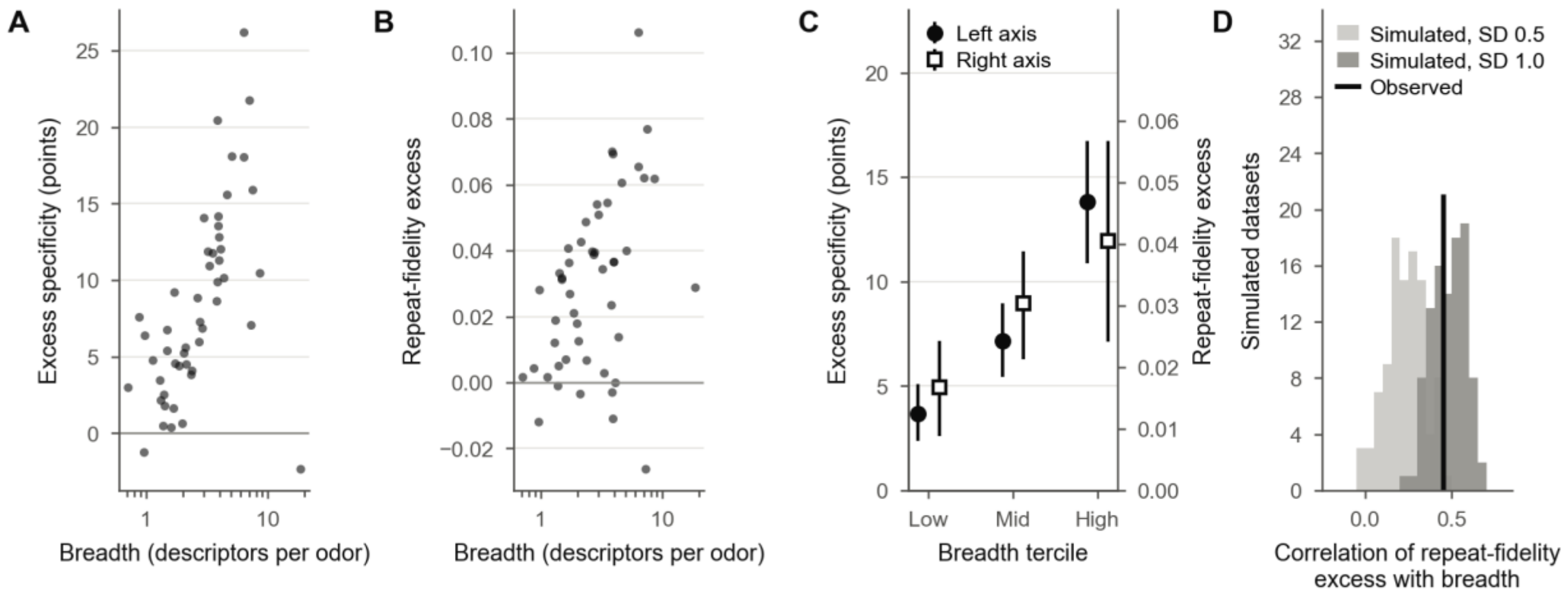

**Fig. S6. Individual structure and response breadth.** (A) Excess specificity of individual axes and (B) bias-corrected repeat-fidelity excess, plotted against breadth for each DREAM participant. (C) Excess specificity (left axis) and repeat-fidelity excess (right axis) within breadth terciles, with 95% participant-bootstrap intervals. Breadth is the mean number of the 19 descriptors applied per odor. (D) Correlation between repeat-fidelity excess and breadth in datasets

simulated with the same participant × odor effect for every participant, at two effect sizes, compared with the observed correlation.

**Table S1. Data flow and inclusion.** Participants, molecules and profiles at each processing step for DREAM and Bierling, with reasons for exclusion.

## A. DREAM

| Step | Profiles | Participants | Molecules |
| --- | --- | --- | --- |
| Source rows (training and test files) | 38,465 | 49 | 407 |
| High concentration: all presentations | 20,923 | 49 | 407 |
| High: complete profiles (odor perceived) | 18,237 | 49 | 407 |
| High: first presentations, complete | 17,387 | 49 | 407 |
| Low concentration: all presentations | 17,542 | 49 | 338 |
| Low: complete profiles (odor perceived) | 10,760 | 49 | 338 |
| Low: first presentations, complete | 10,137 | 49 | 338 |
| Held-out axes: fitting set | 11,530 | 49 | 270 |
| Held-out axes: published test set | 3,017 | 49 | 69 |
| Held-out axes: chemically dissimilar holdout | 2,840 | 49 | 68 |
| Concentration transfer: high, fitting set | 11,530 | 49 | 270 |
| Concentration transfer: high, evaluation set | 2,840 | 49 | 68 |
| Concentration transfer: low, fitting set | 8,103 | 49 | 270 |
| Concentration transfer: low, evaluation set | 2,034 | 49 | 68 |
| Repeats, high: pairs complete on both presentations | 741 | 49 | 20 |
| Repeats, low: pairs complete on both presentations | 494 | 49 | 20 |

Profiles are participant × molecule × concentration × presentation records. Descriptor ratings were collected only when the participant reported perceiving an odor; records without ratings (blank profiles) were excluded, never counted as non-application. All 49 participants met the eligibility rules of every analysis (at least 50 complete fitting profiles and 10 in each evaluation set for the held-out axes; 40 and 10 for the concentration transfer). Repeated molecules: 20 molecules presented twice at each concentration.

## B. Bierling

| Step | Participants | Odors | Profiles |
| --- | --- | --- | --- |
| Main study: all participants | 1,254 | 73 | 12,540 |
| Excluded in the source data (see note) | 87 | | |
| Included | 1,167 | 73 | 11,670 |
| Patients with olfactory dysfunction (excluded) | 48 | | |
| Healthy participants (home and laboratory) | 1,119 | 73 | 11,190 |
| with at least one complete 16-descriptor profile | 1,089 | 73 | 10,799 |
| complete profiles on molecules shared with DREAM | 1,089 | 57 | 8,856 |
| Healthy laboratory participants with Sniffin' Sticks scores | 231 | | |
| sensitivity: with patients | 279 | | |
| Retest cohort (two occasions, 4–11 days apart) | 60 | 6 | 720 |

Exclusion reasons recorded in the source data: nasal or olfactory complaint 76; health 4; pregnancy 3; ear, nose and throat condition 2; health and nasal complaint 1; ear, nose and throat condition and nasal complaint 1. Among healthy participants, 389 blank and 2 partial profiles were excluded. Each main-study participant described 10 odors. The retest cohort did not take part in the main study; its 6 odors are listed in Materials and methods.

**Table S2. Variance partition.** Latent-scale variance shares for each descriptor and dataset, including a model with a participant × molecule term fitted to the repeated molecules, with the settings and convergence of each model.

## A. Molecule and participant random effects, all first-presentation profiles (%)

| Descriptor | DREAM high: applied | DREAM high: molecule | DREAM high: participant | DREAM high: remaining | DREAM low: applied | DREAM low: molecule | DREAM low: participant | DREAM low: remaining | Bierling main: applied | Bierling main: molecule | Bierling main: participant | Bierling main: remaining |
|---|---|---|---|---|---|---|---|---|---|---|---|---|
| acid | 0.213 | 7.1 | 38.9 | 54.0 | 0.168 | 4.1 | 42.9 | 53.0 | – | – | – | – |
| ammonia/urinous | 0.171 | 7.5 | 39.0 | 53.4 | 0.130 | 5.5 | 41.4 | 53.1 | 0.109 | 14.9 | 24.2 | 60.9 |
| bakery | 0.104 | 15.5 | 36.5 | 48.0 | 0.095 | 10.4 | 42.6 | 46.9 | 0.097 | 33.1 | 14.1 | 52.8 |
| burnt | 0.167 | 10.7 | 44.4 | 44.9 | 0.145 | 7.5 | 43.3 | 49.3 | 0.051 | 18.7 | 25.9 | 55.4 |
| chemical | 0.393 | 11.4 | 32.5 | 56.0 | 0.307 | 6.1 | 39.3 | 54.6 | 0.597 | 16.9 | 12.5 | 70.6 |
| cold | 0.141 | 3.6 | 59.8 | 36.6 | 0.138 | 2.8 | 58.4 | 38.8 | – | – | – | – |
| decayed | 0.157 | 12.1 | 37.2 | 50.7 | 0.134 | 9.9 | 36.6 | 53.4 | 0.108 | 16.7 | 22.2 | 61.1 |
| fish | 0.063 | 15.6 | 42.1 | 42.3 | 0.058 | 10.5 | 46.4 | 43.1 | 0.017 | 7.9 | 34.3 | 57.9 |
| flower | 0.165 | 14.0 | 37.2 | 48.8 | 0.164 | 9.2 | 38.6 | 52.3 | 0.317 | 16.9 | 12.6 | 70.5 |
| fruit | 0.163 | 25.1 | 30.9 | 44.1 | 0.124 | 17.0 | 35.2 | 47.8 | 0.358 | 23.6 | 12.1 | 64.3 |
| garlic | 0.098 | 15.3 | 42.1 | 42.6 | 0.097 | 11.0 | 50.5 | 38.6 | 0.023 | 12.4 | 32.8 | 54.8 |
| grass | 0.100 | 7.8 | 39.8 | 52.4 | 0.113 | 5.0 | 40.3 | 54.7 | 0.103 | 13.6 | 24.6 | 61.8 |
| musky | 0.228 | 6.7 | 38.3 | 55.0 | 0.252 | 4.2 | 39.8 | 56.0 | 0.130 | 6.5 | 27.4 | 66.1 |
| sour | 0.233 | 6.0 | 38.8 | 55.2 | 0.218 | 4.2 | 41.5 | 54.3 | 0.224 | 10.3 | 23.2 | 66.5 |
| spices | 0.201 | 4.9 | 35.5 | 59.6 | 0.182 | 3.7 | 34.8 | 61.4 | 0.310 | 15.7 | 20.2 | 64.1 |
| sweaty | 0.134 | 10.1 | 35.4 | 54.5 | 0.141 | 6.0 | 38.2 | 55.8 | 0.066 | 18.7 | 23.6 | 57.7 |
| sweet | 0.341 | 27.3 | 24.1 | 48.6 | 0.319 | 16.4 | 29.0 | 54.6 | 0.497 | 22.4 | 16.6 | 61.1 |
| warm | 0.184 | 1.8 | 53.5 | 44.7 | 0.180 | 1.7 | 53.7 | 44.6 | – | – | – | – |
| wood | 0.103 | 5.0 | 39.3 | 55.7 | 0.111 | 3.4 | 42.3 | 54.4 | 0.131 | 13.9 | 20.7 | 65.5 |
| Mean | 0.177 | 10.9 | 39.2 | 49.8 | 0.162 | 7.3 | 41.8 | 50.9 | 0.196 | 16.4 | 21.7 | 61.9 |

Profiles per descriptor: DREAM high 17,387, DREAM low 10,137, Bierling main 10,799. Applied: proportion of profiles in which the descriptor was applied. Remaining: participant × molecule interaction and trial variation combined, with logistic residual variance $\pi^2/3$. Acid, cold and warm were not among the Bierling descriptors. All fits converged; the L-BFGS-B retry was needed for: DREAM high warm.

## B. Model with a participant × molecule term, repeated presentations (%)

| Descriptor | DREAM high: molecule | DREAM high: participant | DREAM high: participant × molecule | DREAM high: trial | DREAM low: molecule | DREAM low: participant | DREAM low: participant × molecule | DREAM low: trial | Bierling retest: molecule | Bierling retest: participant | Bierling retest: participant × molecule | Bierling retest: trial |
|---|---|---|---|---|---|---|---|---|---|---|---|---|
| acid | 6.3 | 38.6 | 5.1 | 50.0 | 3.0 | 37.0 | 4.8 | 55.2 | – | – | – | – |
| ammonia/urinous | 8.0 | 41.0 | 6.4 | 44.5 | 4.8 | 28.0 | 6.7 | 60.5 | 32.5 | 17.2 | 9.9 | 40.4 |
| bakery | 11.7 | 37.8 | 4.3 | 46.3 | 13.7 | 31.9 | 8.0 | 46.5 | 29.0 | 19.3 | 8.1 | 43.5 |
| burnt | 10.8 | 45.1 | 5.2 | 39.0 | 5.0 | 47.5 | 4.0 | 43.5 | 35.7 | 18.6 | 5.6 | 40.0 |
| chemical | 15.1 | 22.7 | 6.6 | 55.6 | 8.3 | 29.4 | 3.8 | 58.5 | 21.1 | 20.8 | 9.2 | 49.0 |
| cold | 4.8 | 48.2 | 4.3 | 42.7 | 3.3 | 48.0 | 3.9 | 44.8 | – | – | – | – |
| decayed | 11.6 | 34.4 | 6.9 | 47.1 | 7.9 | 34.5 | 6.5 | 51.2 | 30.0 | 25.7 | 6.7 | 37.6 |
| fish | 12.4 | 42.2 | 4.2 | 41.2 | 12.8 | 45.5 | 3.4 | 38.3 | 9.9 | 16.7 | 18.1 | 55.4 |
| flower | 14.4 | 30.0 | 9.3 | 46.3 | 12.1 | 27.3 | 4.7 | 55.9 | 21.0 | 12.3 | 22.7 | 44.0 |
| fruit | 25.0 | 26.4 | 7.0 | 41.6 | 18.2 | 33.7 | 3.9 | 44.2 | 19.5 | 1.4 | 46.7 | 32.4 |
| garlic | 22.7 | 34.5 | 3.4 | 39.5 | 15.9 | 42.7 | 3.2 | 38.2 | 8.1 | 27.3 | 12.2 | 52.4 |
| grass | 6.8 | 41.8 | 4.6 | 46.9 | 5.2 | 33.6 | 4.9 | 56.3 | 12.0 | 27.5 | 10.1 | 50.5 |
| musky | 9.1 | 37.8 | 12.3 | 40.8 | 2.2 | 36.3 | 5.3 | 56.2 | 15.5 | 25.9 | 8.7 | 49.9 |
| sour | 5.4 | 36.5 | 5.8 | 52.4 | 5.6 | 30.6 | 4.4 | 59.4 | 20.7 | 24.5 | 10.4 | 44.3 |
| spices | 8.1 | 31.8 | 4.3 | 55.8 | 8.8 | 32.2 | 5.0 | 53.9 | 15.5 | 5.6 | 28.9 | 50.0 |
| sweaty | 8.1 | 33.3 | 9.8 | 48.8 | 4.2 | 30.9 | 6.6 | 58.2 | 16.7 | 21.8 | 14.0 | 47.5 |
| sweet | 31.4 | 23.8 | 9.7 | 35.2 | 20.1 | 19.5 | 6.9 | 53.5 | 21.0 | 20.7 | 18.9 | 39.3 |
| warm | 4.1 | 48.0 | 3.3 | 44.6 | 1.8 | 44.2 | 3.7 | 50.3 | – | – | – | – |
| wood | 12.2 | 31.6 | 7.9 | 48.3 | 7.8 | 27.7 | 5.8 | 58.7 | 10.9 | 14.0 | 10.7 | 64.4 |
| Mean | 12.0 | 36.1 | 6.3 | 45.6 | 8.5 | 34.8 | 5.0 | 51.7 | 20.0 | 18.7 | 15.0 | 46.3 |

Fitted to both presentations of the repeated molecules (DREAM, 20 molecules; 1,482 and 988 profiles per descriptor at high and low concentration) and to both occasions of the Bierling retest cohort (720 profiles). All fits converged. The participant × molecule share is weakly identified with at most two presentations per cell and is reported as descriptive. Settings (both panels): crossed logistic mixed models with random intercepts (statsmodels BinomialBayesMixedGLM, variational Bayes); prior standard deviation 0.5 for the log standard deviations of the random effects and 2.0 for fixed effects; BFGS with an L-BFGS-B retry; shares evaluated at the posterior means of the log standard deviations.

**Table S3. Descriptor weights in complement axes and list-adjacency tests.** Complement-axis weights of each descriptor relative to randomized descriptions, and tests of whether descriptor pairs adjacent in the DREAM and Bierling descriptor lists had larger or more reliable co-application residuals than other pairs.

## A. Descriptor weights

Complement-axis weight of each descriptor: squared loading on the participant's four complement axes (diagonal of the projector), for individual axes and for axes fitted to margin-preserving randomized descriptions; 49 DREAM participants, high concentration. Intervals: participant bootstrap.

| Descriptor | Weight in individual complement axes | Weight in randomized complement axes | Excess weight | 95% CI low | 95% CI high | Participants with positive excess | Participants | p (Wilcoxon) | q (BH, 19 descriptors) |
|---|---|---|---|---|---|---|---|---|---|
| spices | 0.371 | 0.294 | 0.077 | 0.046 | 0.110 | 34 | 49 | 0.000 | 0.000 |
| grass | 0.140 | 0.071 | 0.069 | 0.037 | 0.104 | 36 | 49 | 0.000 | 0.000 |
| wood | 0.145 | 0.082 | 0.063 | 0.039 | 0.092 | 40 | 49 | 0.000 | 0.000 |
| cold | 0.241 | 0.186 | 0.055 | 0.020 | 0.090 | 35 | 49 | 0.000 | 0.000 |
| warm | 0.235 | 0.190 | 0.044 | 0.008 | 0.083 | 33 | 49 | 0.006 | 0.009 |
| burnt | 0.166 | 0.125 | 0.041 | 0.016 | 0.065 | 39 | 49 | 0.000 | 0.000 |
| sour | 0.364 | 0.329 | 0.035 | -0.018 | 0.089 | 29 | 49 | 0.156 | 0.198 |
| garlic | 0.080 | 0.049 | 0.031 | 0.012 | 0.051 | 36 | 49 | 0.000 | 0.000 |
| decayed | 0.225 | 0.201 | 0.024 | -0.021 | 0.072 | 32 | 49 | 0.093 | 0.126 |
| flower | 0.284 | 0.259 | 0.024 | -0.011 | 0.063 | 27 | 49 | 0.243 | 0.271 |
| fish | 0.061 | 0.042 | 0.019 | 0.001 | 0.035 | 40 | 49 | 0.000 | 0.000 |
| bakery | 0.113 | 0.098 | 0.015 | -0.004 | 0.033 | 30 | 49 | 0.054 | 0.079 |
| sweaty | 0.173 | 0.168 | 0.005 | -0.034 | 0.044 | 27 | 49 | 0.333 | 0.351 |
| ammonia/urinous | 0.270 | 0.305 | -0.035 | -0.085 | 0.014 | 26 | 49 | 0.636 | 0.636 |
| chemical | 0.158 | 0.195 | -0.037 | -0.060 | -0.017 | 18 | 49 | 0.004 | 0.007 |
| musky | 0.339 | 0.383 | -0.044 | -0.088 | -0.002 | 23 | 49 | 0.188 | 0.223 |
| fruit | 0.164 | 0.283 | -0.119 | -0.159 | -0.079 | 10 | 49 | 0.000 | 0.000 |
| acid | 0.311 | 0.435 | -0.124 | -0.176 | -0.076 | 14 | 49 | 0.000 | 0.000 |
| sweet | 0.160 | 0.304 | -0.144 | -0.177 | -0.113 | 3 | 49 | 0.000 | 0.000 |

## B. Adjacency tests

Tests of list adjacency: whether descriptor pairs adjacent in the on-screen list had larger co-application residuals, or more reliable person-specific residuals, than other pairs. Residuals as in Section 4.9 (DREAM high concentration, first presentations, 171 pairs); Bierling residuals are relative to the odor means of the main study (healthy participants; 120 pairs of the 16 shared descriptors). Person-specific reliability of a pair: Spearman correlation across participants of the pair's person-specific residual between random halves of the molecules. p from 10,000 random orderings of the list. DREAM list order: bakery, sweet, fruit, fish, garlic, spices, cold, sour, burnt, acid, warm, musky, sweaty, ammonia/urinous, decayed, wood, grass, flower, chemical. Bierling list order: sweet, sour, fruity, spices, bakery, garlic, fish, burnt, decayed, grass, wood, chemical, flower, musky, sweaty, ammonia/urinous. The on-screen orders are not reported for either study.

| List and residuals | Statistic | Estimate | Permutation mean | p (two-sided, 10,000 orderings) | Adjacent pairs |
|---|---|---|---|---|---|
| DREAM list, DREAM residuals (171 pairs) | adjacent minus other pairs: mean residual | 0.116 | 0.000 | 0 | 18 |
| DREAM list, DREAM residuals (171 pairs) | adjacent minus other pairs: mean $\lvert\text{residual}\rvert$ | 0.086 | 0.000 | 0.000 | 18 |
| DREAM list, DREAM residuals (171 pairs) | adjacent minus other pairs: person-specific reliability | 0.054 | 0.000 | 0.079 | 18 |
| DREAM list, DREAM residuals (171 pairs) | regression coefficient of adjacency (with $\lvert\text{group-profile correlation}\rvert$ as covariate) | 0.104 | -0.000 | 0 | 18 |
| adjacent in DREAM list, DREAM residuals (120 shared pairs) | regression coefficient of adjacency (both lists and $\lvert\text{group-profile}$ | 0.148 | -0.001 | 0 | 13 |
| | correlation\| as predictors) | | | | |
| adjacent in Bierling list, DREAM residuals (120 shared pairs) | regression coefficient of adjacency (both lists and \|group-profile correlation\| as predictors) | -0.002 | -0.000 | 0.939 | 15 |
| adjacent in DREAM list, Bierling residuals (120 shared pairs) | regression coefficient of adjacency (both lists and \|group-profile correlation\| as predictors) | 0.080 | 0.000 | 0.002 | 13 |
| adjacent in Bierling list, Bierling residuals (120 shared pairs) | regression coefficient of adjacency (both lists and \|group-profile correlation\| as predictors) | -0.012 | 0.000 | 0.630 | 15 |

Values are rounded to three decimals; the spreadsheet version of Table S3 gives them unrounded.

**Table S4. Intensity and olfactory function.** Within-participant correlations between intensity deviations and descriptor deviations in DREAM, and correlations between individual measures and Sniffin’ Sticks scores in the Bierling laboratory participants, with and without patients.

## A. DREAM, high concentration: intensity (mean within-participant Spearman $\rho$)

| Quantity | Mean $\rho$ | 95% CI | Positive |
| --- | --- | --- | --- |
| Intensity deviation vs count deviation (all first presentations) | 0.10 | 0.07 to 0.13 | 43/49 |
| $\lvert$Intensity deviation$\rvert$ vs squared descriptor deviation (all first presentations) | -0.02 | -0.04 to 0.01 | 20/49 |
| Recurring intensity deviation vs recurring descriptor deviation (repeated molecules) | 0.08 | 0.01 to 0.14 | 31/48 |

Intensity deviation: the participant's intensity rating minus the other participants' mean rating of the molecule. Count deviation: descriptors applied minus the number expected under the rate model. Recurring deviations: products of the deviations on the two presentations. Intervals: participant bootstrap (2,000).

## B. Bierling healthy laboratory participants (n = 231; Spearman $\rho$)

| Measure | Score | $\rho$ | 95% CI | p | q (BH) | n |
| --- | --- | --- | --- | --- | --- | --- |
| Breadth | TDI | -0.04 | -0.18 to 0.09 | 0.511 | 0.682 | 231 |
| Breadth | Threshold | -0.02 | -0.16 to 0.12 | 0.787 | 0.815 | 231 |
| Breadth | Discrimination | -0.05 | -0.18 to 0.08 | 0.449 | 0.682 | 231 |
| Breadth | Identification | 0.04 | -0.08 to 0.17 | 0.502 | 0.682 | 231 |
| Deviation from the group | TDI | -0.10 | -0.23 to 0.03 | 0.116 | 0.309 | 231 |
| Deviation from the group | Threshold | -0.02 | -0.14 to 0.12 | 0.815 | 0.815 | 231 |
| Deviation from the group | Discrimination | -0.16 | -0.29 to -0.03 | 0.015 | 0.059 | 231 |
| Deviation from the group | Identification | -0.03 | -0.15 to 0.10 | 0.661 | 0.755 | 231 |
| Deviation of application rates | TDI | -0.09 | -0.22 to 0.05 | 0.194 | 0.444 | 231 |
| Deviation of application rates | Threshold | -0.05 | -0.17 to 0.08 | 0.477 | 0.682 | 231 |
| Deviation of application rates | Discrimination | -0.11 | -0.24 to 0.02 | 0.105 | 0.309 | 231 |
| Deviation of application rates | Identification | 0.04 | -0.10 to 0.17 | 0.588 | 0.724 | 231 |
| Profile agreement with the group | TDI | 0.20 | 0.07 to 0.33 | 0.002 | 0.017 | 231 |
| Profile agreement with the group | Threshold | 0.08 | -0.06 to 0.20 | 0.235 | 0.469 | 231 |
| Profile agreement with the group | Discrimination | 0.24 | 0.11 to 0.36 | 0.0003 | 0.005 | 231 |
| Profile agreement with the group | Identification | 0.16 | 0.03 to 0.28 | 0.013 | 0.059 | 231 |

## C. Sensitivity: laboratory participants and patients (n = 279; Spearman $\rho$)

| Measure | Score | $\rho$ | 95% CI | p | q (BH) | n |
| --- | --- | --- | --- | --- | --- | --- |
| Breadth | TDI | 0.12 | -0.00 to 0.24 | 0.044 | 0.071 | 279 |
| Breadth | Threshold | 0.13 | 0.00 to 0.25 | 0.033 | 0.071 | 279 |
| Breadth | Discrimination | 0.07 | -0.05 to 0.19 | 0.224 | 0.298 | 279 |
| Breadth | Identification | 0.16 | 0.04 to 0.27 | 0.009 | 0.029 | 279 |
| Deviation from the group | TDI | -0.04 | -0.15 to 0.08 | 0.520 | 0.554 | 279 |
| Deviation from the group | Threshold | 0.04 | -0.08 to 0.16 | 0.457 | 0.522 | 279 |
| Deviation from the group | Discrimination | -0.12 | -0.24 to -0.01 | 0.038 | 0.071 | 279 |
| Deviation from the group | Identification | 0.00 | -0.11 to 0.11 | 0.945 | 0.945 | 279 |
| Deviation of application rates | TDI | -0.15 | -0.26 to -0.03 | 0.011 | 0.029 | 279 |
| Deviation of application rates | Threshold | -0.11 | -0.22 to 0.01 | 0.069 | 0.101 | 279 |
| Deviation of application rates | Discrimination | -0.15 | -0.27 to -0.04 | 0.011 | 0.029 | 279 |
| Deviation of application rates | Identification | -0.07 | -0.18 to 0.05 | 0.244 | 0.301 | 279 |
| Profile agreement with the group | TDI | 0.25 | 0.13 to 0.36 | $<0.0001$ | 0.0002 | 279 |
| Profile agreement with the group | Threshold | 0.12 | 0.00 to 0.24 | 0.043 | 0.071 | 279 |
| Profile agreement with the group | Discrimination | 0.30 | 0.19 to 0.40 | $<0.0001$ | $<0.0001$ | 279 |
| Profile agreement with the group | Identification | 0.21 | 0.09 to 0.32 | 0.0005 | 0.002 | 279 |

Per-participant measures over 10 odors: breadth, the mean number of descriptors applied; deviation from the group, the mean squared difference from the leave-one-out mean profile of the main study on the same odor; deviation of application rates, the mean squared difference between the participant's rates and the group's rates on the same odors; profile agreement, the mean Pearson correlation between the participant's and the group's profiles. Benjamini-Hochberg correction across the 16 tests of each sample. Intervals: participant bootstrap (2,000). Descriptive; each participant contributes 10 odors.

**Table S5. Descriptors and molecules shared by DREAM and Bierling.** Mapping of the 16 shared descriptors with the German labels used in the Bierling study, and list of the 57 shared molecules.

## A. Shared descriptors

| DREAM descriptor | Bierling descriptor | German label | Position, DREAM list | Position, Bierling list |
|---|---|---|---|---|
| sweet | sweet | süß | 2 | 1 |
| sour | sour | sauer | 8 | 2 |
| fruit | fruity | fruchtig | 3 | 3 |
| spices | spices | würzig | 6 | 4 |
| bakery | bakery | nach Backware | 1 | 5 |
| garlic | garlic | nach Knoblauch | 5 | 6 |
| fish | fish | nach Fisch | 4 | 7 |
| burnt | burnt | verbrannt | 9 | 8 |
| decayed | decayed | verwest | 15 | 9 |
| grass | grass | nach Gras | 17 | 10 |
| wood | wood | nach Holz | 16 | 11 |
| chemical | chemical | chemisch | 19 | 12 |
| flower | flower | blumig | 18 | 13 |
| musky | musky | moschusartig | 12 | 14 |
| sweaty | sweaty | not reported | 13 | 15 |
| ammonia/urinous | ammonia/urinous | nach Ammoniak/Urin | 14 | 16 |

German labels as used in the Bierling study; the source publication does not report the label for sweaty. DREAM descriptors not used by Bierling: acid, cold, warm. DREAM list positions exclude edible and intensity/pleasantness scales.

## B. Shared molecules (n = 57)

| Molecule | CID | DREAM participants | Bierling participants | Bierling odor set(s) |
|---|---|---|---|---|
| acetophenone | 7410 | 49 | 124 | 3 |
| acetovanillone | 2214 | 47 | 115 | 6 |
| 2-acetylpyridine | 14286 | 49 | 124 | 7 |
| 2′-aminoacetophenone | 11086 | 49 | 130 | 5 |
| amyl butyrate | 10890 | 45 | 115 | 6 |
| amyl hexanoate | 10886 | 48 | 107 | 6 |
| anisole | 7519 | 48 | 117 | 9 |
| benzaldehyde | 240 | 49 | 113 | 1 |
| benzyl acetate | 8785 | 45 | 1086 | 1, 2, 3, 4, 5, 6, 7, 8, 9 |
| benzyl propionate | 31219 | 42 | 118 | 4 |
| butyraldehyde | 261 | 48 | 124 | 7 |
| (R)-(+)-camphor | 159055 | 49 | 117 | 9 |
| (R)-(−)-carvone | 439570 | 49 | 112 | 1 |
| (S)-(−)-β-citronellol | 7793 | 49 | 115 | 6 |
| cuminaldehyde | 326 | 43 | 129 | 5 |
| γ-decalactone | 12813 | 48 | 1085 | 1, 2, 3, 4, 5, 6, 7, 8, 9 |
| dibenzyl ether | 7657 | 49 | 114 | 8 |
| dibenzyl ketone | 7593 | 48 | 114 | 8 |
| dihydrocoumarin | 660 | 49 | 128 | 2 |
| dihydrojasmone | 62378 | 47 | 115 | 6 |
| 1,3-dimethoxybenzene | 9025 | 49 | 123 | 3 |
| 2,4-dimethyl-3-cyclohexene-1-carboxaldehyde | 93375 | 45 | 124 | 7 |
| ethyl 2-furoate | 11980 | 48 | 122 | 4 |
| ethyl 3-hydroxyhexanoate | 61293 | 49 | 124 | 7 |
| ethyl propionate | 7749 | 48 | 121 | 4 |
| ethyl valerate | 10882 | 48 | 128 | 5 |
| 2-ethylpyrazine | 26331 | 49 | 122 | 4 |
| eucalyptol | 2758 | 47 | 112 | 1 |
| eugenol | 3314 | 48 | 124 | 3 |
| geraniol | 637566 | 48 | 117 | 9 |
| guaiacol | 460 | 47 | 128 | 2 |
| guaiacyl phenylacetate | 61331 | 48 | 109 | 6 |
| 1-heptanol | 8129 | 47 | 128 | 2 |
| hexanoic acid | 8892 | 49 | 117 | 9 |
| 1-hexanol | 8103 | 40 | 128 | 5 |
| 3-hexanol | 12178 | 49 | 121 | 4 |
| isobutyraldehyde | 6561 | 49 | 117 | 9 |
| 2-isopropyl-5-methylanisole | 14104 | 43 | 123 | 3 |
| menthyl isovalerate | 565690 | 38 | 114 | 8 |
| methyl anthranilate | 8635 | 48 | 121 | 4 |
| methyl isoeugenol | 637776 | 36 | 123 | 3 |
| methyl salicylate | 4133 | 49 | 128 | 2 |
| nonyl acetate | 8918 | 49 | 124 | 7 |
| 1-octanol | 957 | 48 | 129 | 5 |
| 1-octen-3-ol | 18827 | 49 | 113 | 1 |
| p-anisaldehyde | 31244 | 47 | 112 | 1 |
| p-ethoxybenzaldehyde | 24834 | 47 | 123 | 3 |
| p-tolyl acetate | 8797 | 49 | 112 | 1 |
| ω-pentadecalactone | 235414 | 46 | 114 | 8 |
| 2-phenylethanol | 6054 | 49 | 300 | 1, 2, 3, 9 |
| 2-phenylethyl benzoate | 7194 | 38 | 118 | 7 |
| 2-propanol | 3776 | 17 | 114 | 8 |
| propyl butyrate | 7770 | 49 | 121 | 4 |
| δ-tetradecalactone | 520296 | 33 | 99 | 2 |
| tonalide (AHTN) | 89440 | 46 | 115 | 6 |
| tributyrin | 6050 | 46 | 69 | 1 |
| 1-undecanol | 8184 | 47 | 117 | 9 |

Molecules were matched by PubChem CID. Participant counts are complete first-presentation profiles at high concentration (DREAM) and complete profiles of healthy main-study participants (Bierling). Amyl hexanoate is the odor coded Allycap, identified as amyl caproate (CID 10886) in version 3 of the Bierling data and as allyl caproate in the data paper.

**Table S6. Robustness to the slider threshold.** Main DREAM results with a descriptor counted as applied when its rating exceeded 0 (as reported), 5 or 10 of 100, and with the original rule after removing participants 46 and 42, and the amount of data retained under each rule.

## A. Main DREAM results (estimate, 95% interval; participants with a positive estimate)

| Quantity | > 0 (reported) | > 5 | > 10 | > 0, without participants 42 and 46 |
|---|---|---|---|---|
| Reproducible share of between-person disagreement, high concentration (%) | 37.9 (26.6 to 49.5); 49/49 | 28.8 (22.6 to 34.9); 44/49 | 27.9 (21.3 to 34.3); 44/49 | 30.5 (24.7 to 35.9); 43/47 |
| Reproducible share of between-person disagreement, low concentration (%) | 33.1 (21.5 to 45.3); 47/49 | 28.7 (20.7 to 35.8); 48/49 | 30.3 (21.1 to 37.9); 48/49 | 27.4 (18.6 to 34.7); 43/47 |
| Recurring deviation, share of total deviation from the group (%) | 37.6 (28.3 to 47.8); 49/49 | 30.3 (24.6 to 35.9); 48/49 | 29.1 (23.0 to 35.3); 47/49 | 31.6 (25.8 to 37.3); 47/47 |
| Own minus group axes, held-out capture (points) | 13.6 (11.5 to 16.0); 49/49 | 13.4 (11.1 to 16.1); 49/49 | 13.1 (10.9 to 15.6); 49/49 | 13.1 (10.8 to 15.4); 47/47 |
| Excess specificity of own axes over randomized descriptions (points) | 8.3 (6.4 to 10.4); 47/49 | 7.5 (5.6 to 9.4); 47/49 | 7.0 (5.2 to 8.8); 46/49 | 8.5 (6.5 to 10.5); 46/47 |
| Excess specificity, structurally dissimilar holdout (points) | 8.1 (6.2 to 10.0); 46/49 | 7.6 (5.7 to 9.5); 47/49 | 6.9 (5.1 to 8.9); 45/49 | 8.2 (6.3 to 10.1); 45/47 |
| Own complement axes minus complement axes of randomized descriptions (points) | 4.6 (3.2 to 5.8); 43/49 | 4.0 (2.8 to 5.2); 43/49 | 3.8 (2.5 to 4.9); 43/49 | 4.4 (3.1 to 5.7); 43/47 |
| Excess specificity, axes fitted at low and evaluated at high (points) | 8.2 (6.2 to 10.1); 44/49 | 7.3 (5.5 to 9.2); 45/49 | 7.0 (5.3 to 8.9); 45/49 | 8.3 (6.5 to 10.3); 43/47 |
| Excess specificity, axes fitted and evaluated at high (points) | 8.1 (6.3 to 10.0); 47/49 | 7.6 (5.7 to 9.5); 47/49 | 6.9 (5.1 to 8.8); 45/49 | 8.2 (6.3 to 10.1); 45/47 |
| Across minus within concentration (points) | 0.1 (-1.2 to 1.4); 23/49 | -0.2 (-1.5 to 1.1); 21/49 | 0.1 (-1.0 to 1.3); 23/49 | 0.2 (-1.1 to 1.4); 23/47 |
| Repeat agreement outside the shared map, own repeat (r) | 0.151 (0.115 to 0.188) | 0.151 (0.115 to 0.190) | 0.142 (0.103 to 0.185) | 0.153 (0.116 to 0.190) |
| Repeat agreement outside the shared map, other participants (r) | 0.022 (0.017 to 0.026) | 0.020 (0.016 to 0.025) | 0.020 (0.015 to 0.025) | 0.021 (0.017 to 0.026) |
| Repeat agreement outside the shared map, own minus other participants (r) | 0.129 (0.094 to 0.164); 39/49 | 0.131 (0.097 to 0.167); 40/49 | 0.122 (0.085 to 0.159); 38/49 | 0.132 (0.096 to 0.166); 38/47 |
| Repeat-fidelity excess over the rate model, bias-corrected (r) | 0.029 (0.018 to 0.041); 43/49 | 0.025 (0.014 to 0.037); 42/49 | 0.021 (0.011 to 0.031); 43/49 | 0.029 (0.018 to 0.041); 41/47 |
| Person-specific co-application, own minus other participants (r) | 0.61 (0.57 to 0.65); 49/49 | 0.60 (0.56 to 0.64); 49/49 | 0.57 (0.53 to 0.62); 49/49 | 0.60 (0.56 to 0.65); 47/47 |
| Share of the log-likelihood gain: application rates (%) | 69.3 (51.2 to 81.9); 45/49 | 57.6 (46.8 to 66.7); 44/49 | 52.9 (40.2 to 63.0); 43/49 | 55.6 (46.9 to 64.1); 44/47 |
| Share of the log-likelihood gain: co-application (%) | 25.6 (14.7 to 42.3); 45/49 | 36.5 (27.6 to 48.1); 44/49 | 40.5 (30.5 to 53.8); 44/49 | 37.7 (29.8 to 46.6); 43/47 |
| Share of the log-likelihood gain: odor-specific part (%) | 5.1 (2.7 to 8.7); 36/49 | 5.9 (1.3 to 9.6); 35/49 | 6.5 (2.7 to 10.0); 37/49 | 6.7 (3.0 to 10.0); 34/47 |

## B. Data under each rule (high concentration, first presentations)

| Rule | Participants | Complete profiles | Applications kept (%) | Descriptors per profile (of 19) | Profiles with no descriptor |
|---|---|---|---|---|---|
| > 0 (reported) | 49 | 17,387 | 100.0 | 3.36 | 1,097 (6.3%) |
| > 5 | 49 | 17,387 | 83.3 | 2.80 | 1,365 (7.9%) |
| > 10 | 49 | 17,387 | 74.5 | 2.50 | 1,853 (10.7%) |
| > 0, without participants 42 and 46 | 47 | 16,727 | 100.0 | 2.98 | 1,097 (6.6%) |

Of all ratings above 0 at high concentration on first presentation, 16.7% were 5 or less and 25.5% were 10 or less; five participants gave ratings of 5 or less on more than a quarter of their applications, most of all participants 46 (84%) and 42 (49%). Each estimator, resampling scheme and seed is the one used for the reported results, and the > 0 column reproduces the reported values exactly. Profile inclusion is unchanged: a complete profile with no rating above the threshold enters as a profile with no descriptor applied. Counts are participants with a positive per-participant estimate (for the reproducible share, more disagreement between than within people; for the nested-model shares, an improvement in prediction); none is given for the agreement values themselves. Bierling answers were yes or no and are unaffected.